\documentclass[a4paper,12pt]{elsarticle}
\usepackage{amsmath,amssymb,amsthm}
\usepackage{url}
\usepackage{booktabs}
\usepackage[ruled,vlined]{algorithm2e}
\usepackage{tikz}

\newtheorem{theorem}{Theorem}
\newtheorem{lemma}{Lemma}
\newtheorem{proposition}{Proposition}
\newtheorem{observation}{Observation}
\newtheorem{corollary}{Corollary}
\theoremstyle{definition}
\newtheorem{definition}{Definition}
\newtheoremstyle{exampstyle}
  {\topsep} 
  {\topsep} 
  {} 
  {} 
  {\bfseries} 
  {.} 
  {.5em} 
  {} 
\theoremstyle{exampstyle} \newtheorem{example}{Example}
\theoremstyle{remark}
\newtheorem{remark}{Remark}

\newcommand{\lat}{{\ensuremath{\mathbf{L}}}}
\newcommand{\Lc}{\ensuremath{\mathsf{L}}}
\newcommand{\Impl}{\!\Rightarrow\!}
\newcommand{\up}{{\uparrow}}
\newcommand{\down}{{\downarrow}}
\newcommand{\Int}{\ensuremath{\mathrm{Int}}}
\newcommand{\Mod}{\ensuremath{\mathrm{Mod}}}
\newcommand{\tu}[1]{\langle #1\rangle}
\newcommand{\hedge}{\ast}
\newcommand{\E}{\ensuremath{\mathbb{E}}}
\newcommand{\rep}[1]{{\lfloor #1\rfloor}}
\newcommand{\ext}[1]{{\lceil #1\rceil}}
\newcommand{\evord}{\mathrel{\trianglelefteq}}
\newcommand{\evords}{\mathrel{\vartriangleleft}}
\newcommand{\supp}{\ensuremath{\mathrm{supp}}}
\newcommand{\card}{\ensuremath{\mathrm{card}}}

\begin{document}
\begin{frontmatter}

\title{LinCbO for data with grades:\\ computing the Duquenne--Guigues basis of a fuzzy formal context}

\author{Jan Konecny\corref{cor1}}
\ead{jan.konecny@upol.cz}
\cortext[cor1]{Corresponding author}

\address{Dept.\,Computer Science, Palack\'y University Olomouc \\
	17.\,listopadu 12, CZ--77146 Olomouc, Czech Republic}

\begin{abstract}
We adapt LinCbO, our fast algorithm for computing the Duquenne--Guigues
basis of a formal context, to contexts with graded attributes over a
finite residuated lattice with globalization. Graded attribute sets
are represented by crisp sets of attribute--degree pairs, so the tree
traversal and the canonicity test of CbO carry over unchanged, while
the closures are computed by an extended version of Belohlavek \&
Vychodil's graded LinClosure. We prove the correctness of the
algorithm, including the behavior of the incrementally built theory
on the rejected candidates. We observe that the strict-subsethood
bookkeeping of graded LinClosure is unnecessary in the lectic
enumeration of the basis, and that the approach does not require a
linearly ordered scale: buckets indexed by the degrees replace the
sorted lists without increasing the complexity bound of the linear
case. The LCM-like
pruning of LinCbO transfers as well. On real datasets scaled
ordinally into grades, the algorithm is faster than the graded
NextClosure with graded LinClosure and an early stop by a median
factor of $9.8$ ($3$ to $25$ on runs of at least $100$\,ms). A
controlled ablation shows that the reuse of the counters is decisive:
without it, our CbO traversal is slower than the baseline. We show that
the graded basis is the ordinary basis of the thresholded binary table
relative to background implications, so that the ordinary LinCbO
with these implications computes it as well, already $4.9$ times
faster than the baseline; the graded algorithm is
faster by a median factor of $2.0$ (and by $1.5$ to $1.7$ when LinCbO
uses the best of ten orders of the columns), and by $2.2$ than our own code on
the thresholded table with explicit background implications. On
random contexts over chains and non-linear lattices, this advantage
grows with the height of the lattice, up to $8.4$ for a chain with
$17$ degrees.
\end{abstract}


\end{frontmatter}

\section{Introduction}
The Duquenne--Guigues basis \cite{GuDu} is a minimal set of attribute
implications carrying complete information about the implicational
dependencies of a formal context in Formal Concept Analysis (FCA). In
the ordinary setting, we introduced LinCbO \cite{JaKoKr:LinCbO}, a
fast algorithm for its computation which combines Kuznetsov's
Close-by-One (CbO) \cite{Kuz:CbO} with an enhanced LinClosure
\cite{BeBe:LinClosure,Mai:TRD}. Later, we equipped it with pruning
techniques \cite{JaKoKr:Pruning}, among them those inspired by the LCM
algorithm of Uno et al.\ \cite{Uno:LCM}.

In the setting of data with graded (fuzzy) attributes, the theory of
attribute implications and their non-redundant bases was developed by
Belohlavek \& Vychodil \cite{BeVy:ICFCA06,BeVy:ADG1,BeVy:ADG2}. On the
algorithmic side, the state of the art is Belohlavek \& Vychodil's
graded LinClosure (shortly GLinClosure) \cite{BeVy:GLinClosure} used
in combination with their graded extension of Ganter's NextClosure
\cite{Gan:NextClosure} \cite[Alg.~2]{BeVy:ADG2}.
Both assume a finite \emph{linearly ordered}
residuated lattice; with globalization, which is our setting, the
computed theory is a minimal basis (for a general hedge, it is complete
but possibly redundant \cite[Rem.~5(1)]{BeVy:ADG2}).
We restrict ourselves to globalization for this reason: it is the
case in which the pseudo-intents determine a unique basis of minimal
size, which is what an algorithm for the Duquenne--Guigues basis
is expected to compute; for other hedges, non-redundant bases are
obtained by different means \cite{Vy:WNR}.
With globalization, the validity of graded attribute implications
depends only on the order of the degrees (Remark~\ref{rem:orderonly}),
and the graded basis can be expressed by an ordinary basis of the
thresholded table relative to background implications
(Proposition~\ref{prop:background}). One might therefore expect that
data with grades are best processed by ordinary FCA after
thresholding. Our experiments suggest the opposite: an algorithm which works
natively with graded attribute sets, i.e.\ with one attribute and its
degree instead of a chain of binary attributes linked by background
implications, is faster, and its advantage grows with the number of
degrees. On random contexts over a chain with $17$ degrees, it is
more than eight times
faster than the same code run on the thresholded table with a
minimal set of explicit background implications, and still
$2.7$ times faster than a crisp variant which applies them
implicitly; on our real data with at most $7$ degrees, the factors are
$1.3$--$3.0$ and $1.5$, respectively. In this sense, the graded
representation of data is not only a modeling choice but can also be
a computational advantage.
The graded NextClosure is also
publicly available, with the identity in place of the hedge (in version
2.1.0, which we used), in the
\textsf{fcaR} package of the M\'alaga school
\cite{CoEnLoMo:fcaR}, which combines the computation of the basis with
automated reasoning based on their simplification logic. Automated
reasoning with attribute dependencies in data with grades is also
addressed by the prover of Belohlavek, Cordero, Enciso, Mora \&
Vychodil \cite{BeCoEnMoVy:Prover}. Such tools decide entailment, but
they do not aim at computing bases. For the other
output of graded FCA, the concept lattice, fast fixpoint-enumeration
algorithms are available, namely the direct one of Belohlavek, De
Baets, Outrata \& Vychodil \cite{BeDBOuVy:TFS} and the reduction-based
one of \cite{BeKo:Reduction}, and the CbO-like algorithms of
L\'opez-Rodr\'{\i}guez et al.\ \cite{LoOjMoBe:FCbO}, which work
directly with graded attribute sets. However, they do not compute
pseudo-intents. A different route to the graded basis with
globalization was taken by Vychodil \cite{Vy:WNR1}, who transforms an
arbitrary complete set of graded attribute implications into the basis
given by the pseudo-intents. Our algorithm, like the graded NextClosure,
computes the basis directly from the data.
Vychodil \cite{Vy:WNR} extends this to general hedges: he transforms
a given set of implications into an equivalent non-redundant one with
witnessed non-redundancy and constructs bases given by general systems
of pseudo-intents from complete sets. Ojeda-Hern\'andez \&
L\'opez-Rodr\'{\i}guez \cite{OjLo:DirectOpt} transform a given
system over a finite chain, with the identity in place of the
hedge, into an equivalent direct-optimal one, i.e.\ a system from which
the closure is obtained in a single pass through the implications and
in which no implication and no attribute is redundant
\cite[Def.~8]{OjLo:DirectOpt}; such systems differ from the
Duquenne--Guigues basis.
Bases given by pseudo-intents were recently
studied also in multi-adjoint concept lattices with hedges by Cornejo,
Medina \& Oca\~na \cite{CoMeOc:MultiAdjoint}.

In the present paper, we bring the LinCbO approach to the graded
setting in two ways: natively, by an algorithm working with graded
attribute sets (GLinCbO), and via a reduction which allows the
ordinary LinCbO with background implications to compute the graded
basis from the thresholded binary table. Both improve upon this state
of the art; the native algorithm is the faster one, increasingly so
with the number of degrees. We consider the following to be the main
contributions of the paper:
\begin{itemize}
\item We utilize the cutlike representation of graded attribute sets
by crisp sets of attribute--degree pairs \cite[Sec.~3.1]{Bel:FRS},
with a linear order on the pairs (Section~\ref{sec:events}). This
reduces the enumeration part of the problem to the ordinary setting,
i.e.\ the CbO tree, its canonicity test, and the incremental
construction of the basis carry over. We prove the correctness of the
whole scheme (Theorems~\ref{thm:fcbo} and~\ref{thm:lectic}). The proof
of Theorem~\ref{thm:lectic} also covers the closures computed for the
\emph{rejected} candidates.
We build on the same
reduction as \cite{BeKo:Reduction}, which computes fuzzy \emph{concept
lattices} by wrapped ordinary algorithms. We apply it to the theory
closure $c_{\mathcal T}$ instead of the concept-forming operator and
thereby obtain the Duquenne--Guigues \emph{basis}. The translation
between graded attribute sets and sets of pairs, and the transfer of
validity of implications between a table with grades and its
thresholded binary version, go back to Belohlavek \& Vychodil
\cite{BeVy:FUZZ05} and \cite[Sec.~3]{BeVy:ADG2}, who also show that a basis of the binary
version does not directly yield the graded basis
\cite[Ex.~4]{BeVy:ADG2}.
\item We show that, with globalization, the graded basis is the
ordinary Duquenne--Guigues basis of the thresholded binary table
relative to explicitly given background implications
(Proposition~\ref{prop:background}), also for a non-linear scale.
This gives the second route: any ordinary algorithm for the basis
relative to background implications computes the graded basis. We
implement it by adding the background implications to the public
implementation of LinCbO, and we compare the two routes under
the same implementation conditions (Section~\ref{sec:results}).
\item We observe that the \emph{correctness} of the algorithm does
not require the linearity of the scale, which is assumed by the
closure operator and the algorithms of \cite{BeVy:ADG2} (Thms.~7--10
there) and by GLinClosure \cite{BeVy:GLinClosure}; the theory of the
graded basis with globalization does not need it
\cite[Rem.~3(a), Thms.~4 and~6]{BeVy:ADG2}. Linearity is
exploited only in the data structures of GLinClosure
(Section~\ref{sec:nonlinear}).
We describe modifications (`pair
counters', `chain decomposition' of the scale, and `degree buckets')
which lift this restriction; the last one keeps the complexity bound
of the linear case (Section~\ref{sec:glcnonlin}). We implement and
evaluate the pair counters and the degree buckets; the chain
decomposition is the link between the two and is not implemented.
\item We adapt GLinClosure to the role LinClosure plays in LinCbO,
namely the `early stop' by the canonicity test and the `counter reuse'
along the CbO tree. We observe that the strict-subsethood
bookkeeping of GLinClosure is unnecessary, as in any lectic
enumeration of the basis
(Section~\ref{sec:lincbo}, Proposition~\ref{prop:strictfree}), and
we prove that the resulting algorithm is correct
(Theorem~\ref{thm:algcorrect}).
\item We show how the LCM-like pruning techniques of
\cite{JaKoKr:Pruning} transfer to the graded setting, and we add a
skipping of degrees within a node, which, in terms of the scaled
context, propagates the pruning along the background implications
(Section~\ref{sec:pruning}).
\item We evaluate the algorithm on real datasets scaled ordinally
into grades against the NextClosure-based state of the art and
against the ordinary LinCbO with the background implications, on
random contexts over chains and non-linear lattices, and we verify
the implementation extensively (Section~\ref{sec:experiments}).
\end{itemize}
\paragraph{What is inherited and what is new}
The CbO traversal and its canonicity test \cite{Kuz:CbO}, the
incremental construction of the basis and the counter reuse of LinCbO
\cite{JaKoKr:LinCbO}, the early stop \cite{BaOb}, the LCM-like
pruning rules \cite{JaKoKr:Pruning}, the cutlike representation
\cite{Bel:FRS}, and GLinClosure \cite{BeVy:GLinClosure} are used
without change of their idea. The following parts need new arguments
in the graded setting.
(i) The enumeration over the pairs is wrapped around the theory
closure $c_{\mathcal T}$, which changes during the run. The reduction
of \cite{BeKo:Reduction} computes the fixed points of a given closure
operator and does not cover this; Theorem~\ref{thm:lectic} shows that
the run produces exactly the graded basis, including the behavior of
the theory on the rejected candidates.
(ii) GLinClosure computes a single closure from the empty set. We show
that it may be stopped early and resumed from inherited counters, and
that the counting by degrees is compatible with the inheritance
(Section~\ref{sec:reuse}, Theorem~\ref{thm:algcorrect}).
The following parts are new.
(iii) The strict-subsethood bookkeeping of GLinClosure, i.e.\ its
cardinalities and its waitlist, is unnecessary in any lectic
enumeration of the basis (Proposition~\ref{prop:strictfree}); this
simplifies the graded NextClosure as well.
(iv) The degree skipping (Corollary~\ref{cor:degskip}) has no
counterpart in LinCbO or in its pruning rules, which are indexed by
the pair; in terms of the scaled context, it propagates the
pruning along the background implications. An analogous skipping for
concept lattices was given by L\'opez-Rodr\'{\i}guez et
al.\ \cite{LoOjMoBe:FCbO} (see Section~\ref{sec:pruning}).
(v) The degree buckets, a simple data structure, make the closure,
and thus the whole algorithm, work for any finite residuated lattice
within the complexity bound of the linear case
(Section~\ref{sec:glcnonlin}), whereas the previous algorithms
\cite{BeVy:ADG2,BeVy:GLinClosure} assume a chain.
(vi) Proposition~\ref{prop:background} and the resulting second
route (see above).
In the experiments, we separate the effects of the individual
techniques by an ablation (Section~\ref{sec:results}); the effect of
the counter reuse is isolated exactly, by an engine which differs
from ours only in the initialization of the counters, we compare with the ordinary LinCbO
computing the same basis on the scaled context, both in its public
implementation and in our code, and we compare chains with non-linear
lattices of the same size.

This work is also a step towards the computation of bases
in the isotone setting and in FCA of data with positive and negative
(graded) attributes \cite{BaKo:LCAPN,Ko:AIPN}, see
Section~\ref{sec:conclusions}.

The paper is structured as follows. In Section~\ref{sec:prelim}, we
recall the basic notions of residuated lattices, fuzzy attribute
implications, and the graded Duquenne--Guigues basis.
Section~\ref{sec:events} introduces the cutlike representation of
graded attribute sets by crisp sets of pairs. In
Section~\ref{sec:fcbo}, we describe CbO in the graded setting and
prove its correctness together with the incremental construction of
the basis. Section~\ref{sec:lincbo} presents the graded
LinCbO, its correctness, complexity, and variants for non-linear
scales, and Section~\ref{sec:pruning} transfers the pruning
techniques. Section~\ref{sec:experiments}
contains the experimental evaluation. Finally, in
Section~\ref{sec:conclusions}, we summarize our conclusions and
present directions for our future research.

\section{Preliminaries}
\label{sec:prelim}

\subsection{Truth degrees, graded sets, and fuzzy attribute implications}
We use complete residuated lattices as basic structures of truth
degrees. A complete residuated lattice \cite{Gog:LIC,Bel:FRS} is a
structure $\lat = \tu{\Lc,\wedge,\vee,\otimes,\to,0,1}$ such that
(i)~$\tu{\Lc,\wedge,\vee,0,1}$ is a complete lattice, i.e.\ a partially
ordered set in which arbitrary infima and suprema exist;
(ii)~$\tu{\Lc,\otimes,1}$ is a commutative monoid, i.e.\ $\otimes$ is a
binary operation which is commutative, associative, and
$a \otimes 1 = a$ for each $a \in \Lc$; (iii)~$\otimes$ and $\to$
satisfy adjointness, i.e.
\begin{align}
\label{eq:adjointness}
a \otimes b \le c
\quad\text{if{}f}\quad
a \le b \to c.
\end{align}
$0$ and $1$ denote the least and greatest elements. The partial order
of $\lat$ is denoted by $\le$. Throughout this work, $\lat$ denotes an
arbitrary complete residuated lattice. Elements $a$ of $\Lc$ are called
truth degrees. Operations $\otimes$ (multiplication) and $\to$
(residuum) play the role of (truth functions of) ``fuzzy conjunction''
and ``fuzzy implication''.

Since our algorithms enumerate graded sets, we assume in addition that
$\lat$ is finite. Note that $a \to b = 1$ if{}f $a \le b$. Examples
are the $k$-element \L{}ukasiewicz and G\"odel chains, i.e.\
$\Lc = \{0, \frac{1}{k-1}, \dots, \frac{k-2}{k-1}, 1\}$ with
$a \otimes b = \max(a+b-1,\, 0)$ and $a \to b = \min(1-a+b,\, 1)$
(\L{}ukasiewicz), or $a \otimes b = \min(a, b)$ and $a \to b = b$
for $a > b$, $a \to b = 1$ otherwise (G\"odel).
We do \emph{not} assume that the order of $\lat$ is linear, except
for the data structures of Section~\ref{sec:lincbo} before
Section~\ref{sec:nonlinear}.

A \emph{truth-stressing hedge} \cite{Haj:VeryTrue,BeVy:Hedges} is a
unary operation ${}^\hedge: \Lc \to \Lc$ satisfying $1^\hedge = 1$,
$a^\hedge \le a$, $(a \to b)^\hedge \le a^\hedge \to b^\hedge$, and
$a^{\hedge\hedge} = a^\hedge$. It models an intensifying linguistic
modifier such as ``very true''. The two boundary cases of hedges are
the identity and the \emph{globalization}, given by
$1^\hedge = 1$ and $a^\hedge = 0$ for $a \neq 1$. In the present paper,
we use exclusively the globalization, which reads ``very true'' as
``fully true''. The graded conditions in which it appears collapse
to crisp ones.

An $\lat$-set (or fuzzy set) $A$ in a universe set $Y$ is a mapping
assigning to each $y \in Y$ some truth degree $A(y) \in \Lc$. The set
of all $\lat$-sets in $Y$ is denoted $\Lc^Y$. Operations with $\lat$-sets
are defined componentwise. For instance, the union of $\lat$-sets
$A, B \in \Lc^Y$ is the $\lat$-set $A \cup B$ with
$(A \cup B)(y) = A(y) \vee B(y)$ for each $y \in Y$. For $a \in \Lc$ and
$y \in Y$, we denote by $\{{}^{a\!}/y\}$ the $\lat$-set which assigns
$a$ to $y$ and $0$ to all other elements. The degree of subsethood
of $A$ in $B$ is defined as
\begin{align}
\label{eq:subsethood}
S(A,B) = \textstyle\bigwedge_{y \in Y}\, (A(y) \to B(y)),
\end{align}
i.e.\ the truth degree of ``every element of $A$ belongs to $B$''. We
write $A \subseteq B$ if{}f $S(A,B) = 1$, i.e.\ if{}f $A(y) \le B(y)$
for all $y \in Y$, and denote by
$\supp(A) = \{y \mid A(y) > 0\}$ the support of $A$.
Throughout the paper, $Y = \{1,\dots,n\}$ is a finite set of attributes
and $k = |\Lc|$.

An input to FCA of data with graded attributes is a triplet
$\tu{X,Y,I}$, called a formal $\lat$-context, where $X$ is a finite set
of objects, $Y$ is the set of attributes, and $I \in \Lc^{X \times Y}$ is
an $\lat$-relation between $X$ and $Y$. The degree $I(x,y)$ is
interpreted as the degree to which the object $x$ has the attribute
$y$. The concept-forming operators
${}^\up : \Lc^X \to \Lc^Y$ and ${}^\down: \Lc^Y \to \Lc^X$, parameterized by
the hedge (in our case the globalization) on the object side, are
defined by
\begin{align}
\label{eq:arrows}
A^\up(y) &= \textstyle\bigwedge_{x \in X}\, (A(x)^\hedge \to I(x,y)),
&
B^\down(x) &= \textstyle\bigwedge_{y \in Y}\, (B(y) \to I(x,y))
\end{align}
for $A \in \Lc^X$, $B \in \Lc^Y$ \cite{Bel:FRS,BeVy:ICFCA06,BeVy:ADG1}. A
\emph{formal concept} of $\tu{X,Y,I}$ is a pair $\tu{A,B}$ with
$A^\up = B$ and $B^\down = A$; then $A$ is called its \emph{extent}
and $B$ its \emph{intent}. The composition ${}^{\down\up}$ is a
closure operator on $\Lc^Y$ and its fixed points are exactly the
intents. The set of all intents of $\tu{X,Y,I}$ is denoted
$\Int(X,Y,I)$. Note that with globalization,
\begin{align}
\label{eq:rowmeet}
B^{\down\up}
= \bigwedge\, \{ I(x,\cdot) \mid x \in X,\ B \subseteq I(x,\cdot) \},
\end{align}
i.e.\ $B^{\down\up}$ is the componentwise meet of the object rows
containing $B$, where $I(x,\cdot) \in \Lc^Y$ denotes the row of the
object $x$ in $I$.

A \emph{fuzzy attribute implication} (FAI) over $Y$ is an expression
$L \Impl R$ with $L,R \in \Lc^Y$, its \emph{left-} and
\emph{right-hand side}. (We reserve the letters $A,B$ for extents
and intents.) The degree to which $L \Impl R$ is
\emph{valid} in an $\lat$-set $M \in \Lc^Y$ is defined as
\begin{align}
\label{eq:validity}
\| L \Impl R \|_M = S(L,M)^\hedge \to S(R,M)
\end{align}
\cite{BeVy:ICFCA06,BeVy:ADG1}, i.e.\ the degree of ``if it is very
true that $M$ contains $L$, then $M$ contains $R$''. Since our
hedge is the globalization,
$S(L,M)^\hedge$ equals $1$ if $L \subseteq M$ and $0$ otherwise, and
the validity reduces to the crisp condition
\begin{align}
\label{eq:crispvalid}
\| L \Impl R \|_M = 1
\quad\text{if{}f}\quad
L \subseteq M \text{ implies } R \subseteq M.
\end{align}
A set $\mathcal{T}$ of FAIs is called a \emph{theory}. An $\lat$-set
$M \in \Lc^Y$ is a \emph{model} of $\mathcal{T}$ if every FAI of
$\mathcal{T}$ is valid in $M$ to degree $1$. The set of all models is
denoted $\Mod(\mathcal{T})$.

A theory $\mathcal{T}$ is \emph{complete} in $\tu{X,Y,I}$ if
$\Mod(\mathcal{T}) = \Int(X,Y,I)$, and it is a \emph{basis} of
$\tu{X,Y,I}$ if, moreover, no proper subset of $\mathcal{T}$ is
complete. That is, a complete theory carries the full information
about which $\lat$-sets of attributes are intents of the data, and a
basis is a complete theory from which no implication may be left
out.

\begin{remark}
\label{rem:orderonly}
With globalization, the closure operator ${}^{\down\up}$ on $\Lc^Y$ and
its fixed points $\Int(X,Y,I)$, the models $\Mod(\mathcal{T})$, and the
validity of FAIs \eqref{eq:crispvalid} depend only on the order reduct
$\tu{\Lc,\le}$ of $\lat$. Consequently, so do the pseudo-intents, the
Duquenne--Guigues basis, and the whole computation. This is the
content of \eqref{eq:rowmeet}: globalization lets ${}^\up$ depend
only on the $1$-cut of its argument, which is determined by the
order alone. The graded \emph{extents} do not share this invariance,
as the object-side operator ${}^\down$ really uses the residuum.
For instance, the \L{}ukasiewicz and G\"odel chains of the same length
yield different extents but identical bases. The residuated
structure becomes essential only for general hedges.
\end{remark}

\subsection{Duquenne--Guigues basis in the graded setting}
\label{sec:dg}
A system $\mathcal{P} \subseteq \Lc^Y$ is the \emph{system of
pseudo-intents} of $\tu{X,Y,I}$ if for each $P \in \Lc^Y$ we have
\begin{align}
\label{eq:psint}
P \in \mathcal{P}
\quad\text{if{}f}\quad
P \neq P^{\down\up}
\text{ and }
Q \subset P \text{ implies } Q^{\down\up} \subseteq P
\text{ for each } Q \in \mathcal{P}.
\end{align}
That is, a pseudo-intent is not an intent itself, but it already
contains the intent generated by every strictly smaller
pseudo-intent.
For a finite $\lat$ with globalization, the system
of pseudo-intents exists and is unique \cite[Rem.~3(a)]{BeVy:ADG2}, and
the theory
\begin{align}
\label{eq:dgbasis}
{\mathcal T} = \{ P \Impl P^{\down\up} \mid P \in \mathcal{P} \}
\end{align}
is a non-redundant basis of $\tu{X,Y,I}$ \cite[Thm.~4]{BeVy:ADG2} of
minimal size \cite[Thm.~6]{BeVy:ADG2}; none of these results requires
the linearity of $\lat$.
For the reader's convenience, we include a short self-contained proof
in \ref{app:dg}.

\begin{proposition}
\label{prop:dgany}
Let $\lat$ be finite, not necessarily linear, with globalization.
Then the system $\mathcal{P}$ of pseudo-intents exists and is unique,
the theory \eqref{eq:dgbasis} is complete in $\tu{X,Y,I}$, and every
theory complete in $\tu{X,Y,I}$ has at least $|\mathcal{P}|$ FAIs.
\end{proposition}

Following Belohlavek \& Vychodil \cite[Sec.~2]{BeVy:ADG2}, where the
operator is denoted $[\cdot]_{\mathcal T}$, we define the operator
$c_{\mathcal T}: \Lc^Y \to \Lc^Y$ by
\begin{align}
\label{eq:ct}
c_{\mathcal T}(Z) = \bigcup_{m=0}^{\infty} Z^{{\mathcal T}_m}
\end{align}
where $Z^{\mathcal T} = Z \cup \bigcup\{ R \mid L \Impl R \in {\mathcal T},
L \subset Z\}$, $Z^{{\mathcal T}_0} = Z$, and
$Z^{{\mathcal T}_m} = (Z^{{\mathcal T}_{m-1}})^{\mathcal T}$;
the unions are componentwise suprema in $\Lc^Y$. That is,
$c_{\mathcal T}(Z)$ \emph{fires} the implications of ${\mathcal T}$
(whenever a premise is strictly exceeded, the right-hand side is
added) until nothing new may be added. The strictness of
$L \subset Z$ distinguishes $c_{\mathcal T}$ from the usual closure
under implications. Specifically, an implication does not fire on its
own premise, which is what keeps the pseudo-intents fixed. In the
ordinary setting, $c_{\mathcal T}$ is the operator computed by
LinClosure within LinCbO \cite{JaKoKr:LinCbO}.
The operator $c_{\mathcal T}$ is a closure operator on $\Lc^Y$ and,
for ${\mathcal T}$ given by \eqref{eq:dgbasis}, its fixed points are
exactly the pseudo-intents and the intents \cite[Thm.~9]{BeVy:ADG2}:
\begin{align}
\label{eq:fixpoints}
\mathcal{P} \cup \Int(X,Y,I) = \{ Z \in \Lc^Y \mid c_{\mathcal T}(Z) = Z \}.
\end{align}
Although \cite[Sec.~2]{BeVy:ADG2} assumes a linearly ordered $\lat$,
both statements hold for an arbitrary finite $\lat$
(\ref{app:dg}).
As in the ordinary setting, \eqref{eq:dgbasis}--\eqref{eq:fixpoints}
appear circular: we need $c_{\mathcal T}$ to find $\mathcal{P}$ and
$\mathcal{P}$ to find ${\mathcal T}$. The cycle is broken as in
\cite{JaKoKr:LinCbO}. To compute $c_{\mathcal T}(Z)$, we only need
the FAIs with $L \subset c_{\mathcal T}(Z)$, so it is sufficient to
compute the pseudo-intents in any order extending $\subset$ and to
update the theory on the fly. The enumeration order of our
algorithm has this property (Theorem~\ref{thm:lectic}).

This strategy is already present in the graded setting. Belohlavek \&
Vychodil's graded NextClosure \cite[Alg.~2]{BeVy:ADG2} enumerates the
fixed points of $c_{\mathcal T}$ in a lectic order, updates
${\mathcal T}$ on the fly, and computes the closures by direct
iteration of \eqref{eq:ct}. Replacing the direct iteration by
GLinClosure \cite{BeVy:GLinClosure} yields the state of the art
mentioned in the introduction. (For completeness, Belohlavek \&
Vychodil's Algorithm~1 \cite[Alg.~1]{BeVy:ADG2} computes $\mathcal{P}$
by filtering the list of \emph{all} non-intents, whose length is in
general exponential in $n$.) Both assume a linearly ordered
$\lat$. Our algorithm differs in the enumeration (CbO instead of
NextClosure), in the closure computation (`early stop' and `counter
reuse', Section~\ref{sec:lincbo}), and in not requiring the linearity
of $\lat$ (Section~\ref{sec:nonlinear}).

\section{Cutlike representation of graded attribute sets}
\label{sec:events}

The key construction of the paper is the representation of
$\lat$-sets of attributes by crisp sets of attribute--degree pairs,
following \cite[Sec.~3.1]{Bel:FRS}; the same representation
underlies the reduction of fuzzy closure operators to ordinary ones
in \cite{BeKo:Reduction}. A pair $\tu{y,a}$ stands for the statement
``the attribute $y$ is present at least to the degree $a$'', and an
$\lat$-set is faithfully described by the set of all such statements
it satisfies.

\begin{definition}
Let
\[
\E = \{ \tu{y,a} \mid y \in Y,\ a \in \Lc, a \neq 0 \}
\]
be the set of all (attribute--degree) \emph{pairs} over $Y$.
For an $\lat$-set $B \in \Lc^Y$ we define its \emph{representative set}
\[
\rep{B} = \{ \tu{y,a} \in \E \mid a \le B(y) \},
\]
and for any $S \subseteq \E$ we define the $\lat$-set $\ext{S} \in \Lc^Y$ by
\[
\ext{S}(y) = \textstyle\bigvee\, \{ a \mid \tu{y,a} \in S \}.
\]
A set $S \subseteq \E$ is called \emph{representative} if $S = \rep{\ext{S}}$.
\end{definition}

\noindent
Note that $\ext{\rep{B}} = B$, the map $B \mapsto \rep{B}$ is an
order embedding of $\tu{\Lc^Y,\subseteq}$ into $\tu{2^\E,\subseteq}$,
and $S \subseteq \rep{\ext{S}}$ for every $S \subseteq \E$.
Furthermore, $|\E| = n(k-1)$.

\begin{remark}
\label{rem:principal}
The notions are taken from \cite[Def.~3.24, Thm.~3.25]{Bel:FRS},
where representative sets are described as ``areas under membership
functions'' and defined by two conditions: the set of degrees at
each attribute must be downward closed \emph{and} possess a greatest
element, i.e.\ it must be a principal ideal of $\lat$.
The second
condition is not implied by the first unless $\lat$ is a chain: for
incomparable $a, b \in \Lc$, the downward closed set
$\{c \mid c \le a\} \cup \{c \mid c \le b\}$ is not representative,
as $\rep{\ext{\cdot}}$ completes it to the principal ideal of
$a \vee b$. We deviate from \cite{Bel:FRS} only in omitting the
pairs with the zero degree. Note that the implementation of
GLinClosure \cite{BeVy:GLinClosure} also works with attribute--degree
pairs, but it represents an $\lat$-set $B$ only by the pairs
$\tu{y,B(y)}$ with $B(y) > 0$, i.e.\ not by its representative set.
\end{remark}

Every closure operator on $\Lc^Y$ transfers to $2^\E$. This is not a
new result; it is our earlier reduction with Belohlavek
\cite{BeKo:Reduction}, stated there for an arbitrary truth-stressing
hedge over the universe $Y \times \mathrm{fix}(\hedge)$ and applied
to compute fuzzy concept lattices by wrapped ordinary CbO and Lindig
algorithms. We state it in the form suited for our purposes.

\begin{lemma}[{cf.\ \cite[Sec.~3, Thms.~6 and~7]{BeKo:Reduction}}]
\label{lem:hatc}
Let $c$ be a closure operator on $\tu{\Lc^Y,\subseteq}$. Then
$\hat{c}: 2^\E \to 2^\E$ defined by
\[
\hat{c}(S) = \rep{c(\ext{S})}
\]
is a closure operator on $\tu{2^\E,\subseteq}$ and its fixed points are
exactly the representative sets of fixed points of $c$, i.e.
$\{ \rep{D} \mid D \in \Lc^Y, c(D) = D \}$.
\end{lemma}

In the correspondence with \cite{BeKo:Reduction}, our attribute
side carries the identity hedge, so their universe
$Y \times \mathrm{fix}(\mathrm{id}) = Y \times \Lc$ is our $\E$ up to
the zero-degree pairs, which we omit as they carry no information
($\tu{y,0}$ belongs to every representative set). The globalization
on the object side is what makes the transferred operator an
\emph{ordinary} closure operator. Specifically, the fixed points are
determined by their $1$-cuts in the shifted universe (these are
precisely our representative sets), and the induced crisp operator is
the $1$-cut of the fuzzy closure (\cite[Thm.~6]{BeKo:Reduction}, read
dually). A stronger hedge on the attribute side would instead shrink
$\E$ to $Y \times \mathrm{fix}(\hedge)$; in the extreme case of
globalization, we obtain the two-valued representation.

Therefore, $\tu{\Lc^Y, c}$ and $\tu{2^\E, \hat{c}}$ are two views of the
same closure system, and any ordinary fixpoint-enumeration algorithm
applies; in particular, CbO does. What differs from
\cite{BeKo:Reduction} is the operator the reduction is applied to,
namely the theory closure $c_{\mathcal T}$ rather than the
concept-forming operator ${}^{\down\up}$. The fixed points are then
the pseudo-intents together with the intents, so ordinary CbO yields
the Duquenne--Guigues basis and not merely the concept lattice.
Note that we transfer only the closure operator and not the formal
context itself. That is, we do not compute the Duquenne--Guigues basis
of a scaled crisp context (which would be a different object); the
FAIs remain graded.

In crisp terms, the representative sets are exactly the models of the
\emph{background implications}
\begin{align}
\label{eq:background}
\{\tu{y,a}\} \Impl \{\tu{y,b}\} \text{ for } 0 < b \le a,
\qquad
\{\tu{y,a},\tu{y,b}\} \Impl \{\tu{y,a \vee b}\},
\end{align}
over $\E$ (cf.\ Remark~\ref{rem:principal}; the second kind is
needed only for a non-linear $\lat$). Let
$\tu{X,\E,I^\times}$ be the scaled crisp context with
$\tu{x,\tu{y,a}} \in I^\times$ if{}f $a \le I(x,y)$, i.e.\ the
thresholded table of \cite[Sec.~3]{BeVy:ADG2}, and let ${}^\Uparrow$ and ${}^\Downarrow$ denote
its concept-forming operators.
Recall that, given a set $\mathcal{K}$ of
background implications, a set $P \subseteq \E$ is a
\emph{pseudo-intent relative to} $\mathcal{K}$
\cite{Stu:Background,Gan:Background} if $P$ is a model of
$\mathcal{K}$, $P \neq P^{\Downarrow\Uparrow}$, and $Q^{\Downarrow\Uparrow} \subseteq P$ for every
pseudo-intent $Q \subset P$ relative to $\mathcal{K}$; the
implications $P \Impl P^{\Downarrow\Uparrow}$ then form the Duquenne--Guigues basis
relative to $\mathcal{K}$.

\begin{proposition}
\label{prop:background}
Let $\mathcal{K}$ be the set \eqref{eq:background}. With
globalization, an $\lat$-set $P \in \Lc^Y$ is a pseudo-intent of
$\tu{X,Y,I}$ if{}f $\rep{P}$ is a pseudo-intent of
$\tu{X,\E,I^\times}$ relative to $\mathcal{K}$, and
$\rep{P}^{\Downarrow\Uparrow} = \rep{P^{\down\up}}$. Consequently, $\rep{\cdot}$ maps the
graded Duquenne--Guigues basis \eqref{eq:dgbasis} onto the
Duquenne--Guigues basis of $\tu{X,\E,I^\times}$ relative to
$\mathcal{K}$, and an $\lat$-set $M$ is a model of an FAI
$A \Impl B$ if{}f $\rep{M}$ is a model of $\rep{A} \Impl \rep{B}$.
\end{proposition}

\begin{proof}
First, the models of $\mathcal{K}$ are exactly the representative
sets: a model $S$ has, at every attribute $y$, a downward closed set
of degrees closed under binary joins, which, $\lat$ being finite, is
either empty or a principal ideal without $0$, i.e.\
$S = \rep{\ext{S}}$; the converse is clear. Together with the note
after the definition of $\rep{\cdot}$, this makes $\rep{\cdot}$ an
order isomorphism of $\tu{\Lc^Y,\subseteq}$ onto the models of
$\mathcal{K}$ ordered by inclusion.

Second, $\rep{B}^{\Downarrow\Uparrow} = \rep{B^{\down\up}}$ for every $B \in \Lc^Y$.
Indeed, $\rep{B}^\Downarrow = \{x \mid a \le I(x,y) \text{ for all }
\tu{y,a} \in \rep{B}\} = \{x \in X \mid B \subseteq I(x,\cdot)\}$,
since $a \le B(y)$ for $\tu{y,a} \in \rep{B}$ and $\tu{y,B(y)} \in
\rep{B}$ for $B(y) \neq 0$; this is the crisp set $(B^\down)^\hedge$,
i.e.\ the $1$-cut of $B^\down$. For a crisp $A \subseteq X$, we have
$A^\Uparrow = \{\tu{y,a} \mid a \le \bigwedge_{x \in A} I(x,y)\} = \rep{A^\up}$,
and with globalization, $(B^\down)^\up = ((B^\down)^\hedge)^\up$ by
\eqref{eq:arrows}, which gives $\rep{B}^{\Downarrow\Uparrow} = \rep{B^{\down\up}}$.

Third, every pseudo-intent relative to $\mathcal{K}$ is a model of
$\mathcal{K}$, i.e.\ it equals $\rep{C}$ for a unique $C \in \Lc^Y$.
By the first two steps, $\rep{P} \neq \rep{P}^{\Downarrow\Uparrow}$ if{}f
$P \neq P^{\down\up}$, $\rep{Q} \subset \rep{P}$ if{}f $Q \subset P$,
and $\rep{Q}^{\Downarrow\Uparrow} \subseteq \rep{P}$ if{}f $Q^{\down\up} \subseteq P$.
Both definitions, \eqref{eq:psint} and the relative one, determine
the pseudo-intents by induction along $\subset$, and they correspond
term by term, so the first claim follows by induction on
$|\rep{P}|$. The claim on models follows from \eqref{eq:crispvalid},
since $A \subseteq M$ if{}f $\rep{A} \subseteq \rep{M}$.
\end{proof}

\begin{remark}
\label{rem:background}
Proposition~\ref{prop:background} explains why only the order of
$\lat$ matters (Remark~\ref{rem:orderonly}), and it shows that a
non-linear scale merely changes the background implications. It also
offers an alternative route to the graded basis: any algorithm for
the Duquenne--Guigues basis relative to background implications, such
as the NextClosure-based attribute exploration with background
knowledge \cite{Stu:Background,Gan:Background} or its parallel
version by Kriegel \& Borchmann \cite{KrBo:NextClosures}, applied to
the scaled context. The engine \emph{pairs} of
Section~\ref{sec:glcnonlin} is essentially the crisp LinCbO over
$\E$ for the basis relative to $\mathcal{K}$, with $\mathcal{K}$ not
stored but applied implicitly by $\rep{\cdot}$. What the graded data
structures add on top of it is quantified in
Section~\ref{sec:experiments}.
\end{remark}

For the enumeration we fix a linear order $\evord$ on $\E$. Let
$\preceq$ be an arbitrary fixed linear extension of the order of $\Lc$
(as in \cite[Rem.~1]{LoOjMoBe:FCbO}).
We set
\begin{align}
\label{eq:evord}
\tu{y,a} \evords \tu{z,b}
\quad\text{if{}f}\quad
y < z \text{ or } (y = z \text{ and } b \prec a),
\end{align}
extended by a sentinel $\bot$ with $\bot \evords e$ for all
$e \in \E$. The sentinel serves as the ``last added element'' at the
root of the CbO tree below, where nothing has been added yet.
Within one attribute, \emph{higher} degrees come \emph{first}
($a > b$ implies $\tu{y,a} \evords \tu{y,b}$, since $\preceq$
extends the order of $\Lc$), and incomparable degrees follow a fixed
arbitrary succession.

The \emph{lectic order} induced by $\evord$ on $2^\E$ is defined as
usual, i.e.\ $S <_e S'$ iff $e \in S' \setminus S$ and
$S \cap \mathrm{pred}(e) = S' \cap \mathrm{pred}(e)$, where
$\mathrm{pred}(e) = \{f \in \E \mid f \evords e\}$; and $S < S'$ iff $S <_e S'$
for some $e$. Restricted to representative sets, $<$ is a linear order on $\Lc^Y$
extending $\subset$.

\section{CbO in the graded setting}
\label{sec:fcbo}

Let us first recall the ordinary CbO, formulated for an arbitrary
closure operator $\hat{c}$ on the power set of a finite set $E$ with
a linear order $\evord$ and a sentinel $\bot$. The CbO tree is
traversed as follows: the root is $\hat{c}(\emptyset)$ with the
sentinel $\bot$; at a node $\tu{S, e}$ (where $S$ is a closed set and
$e$ the last added element), for every element $f$ with
$e \evords f$ and $f \notin S$ we form $\hat{c}(S \cup \{f\})$ and
descend into $\tu{\hat{c}(S \cup \{f\}), f}$ if{}f the candidate
passes the \emph{canonicity test}
$\hat{c}(S \cup \{f\}) \cap \mathrm{pred}(f) = S \cap
\mathrm{pred}(f)$, where
$\mathrm{pred}(f) = \{g \in E \mid g \evords f\}$.

\begin{proposition}[\cite{Kuz:CbO}; see also
{\cite[Secs.~2.4 and~3.1]{JaKoKr:LinCbO}}]
\label{prop:cbo}
The ordinary CbO visits every fixed point of $\hat{c}$ exactly once.
With the children explored in the $\evord$-descending order, the
fixed points are visited in the lectic order.
\end{proposition}

Now let $c$ be a closure operator on $\Lc^Y$. The CbO tree for $c$ is
traversed by the graded version of the procedure: the root is
$c(\emptyset)$ with the sentinel pair $\bot$; at a node $\tu{B, e}$
(where $B$ is a closed $\lat$-set and $e$ the last added pair), for
every pair $f = \tu{z,b}$ with $e \evords f$ and $b \not\le B(z)$ we form
\[
D = c(B \cup \{{}^{b\!}/z\})
\]
and descend into $\tu{D, f}$ if{}f $D$ passes the \emph{canonicity
test}:
\begin{align}
\label{eq:cantest}
\rep{D} \cap \mathrm{pred}(f) = \rep{B} \cap \mathrm{pred}(f).
\end{align}

\begin{observation}
\label{obs:cantest}
For $f = \tu{z,b}$, the test \eqref{eq:cantest}
holds if{}f
\begin{itemize}
\item[(i)] $D(w) = B(w)$ for every attribute $w < z$, and
\item[(ii)] $D(z) = b$.
\end{itemize}
\end{observation}

\noindent
Part (i) is the prefix-preservation known from the ordinary CbO;
part (ii) is new in the graded setting: the closure must not
\emph{overshoot} the degree of the added pair at its own attribute.
This is a consequence of the order \eqref{eq:evord}: the pairs
$\tu{z,b'}$ with $b' > b$ precede $\tu{z,b}$, so an overshoot is a
prefix violation on the level of pairs. If the closure overshoots to
$D(z) = b' > b$, (i) holds, and the last added pair lies at an
attribute $y < z$, the same closed set is generated (canonically) via
the pair $\tu{z,b'}$ at the same node instead. For a linear $\lat$,
the last added pair always lies at an attribute $y < z$, since the
pairs at its own attribute that follow it are contained in $\rep{B}$.
The observation does not require the linearity of $\lat$. Indeed,
$b \le D(z)$ always. If $D(z) \neq b$, then $b \prec D(z)$, so
$\tu{z,D(z)} \evords f$, and $\tu{z,D(z)} \notin \rep{B}$ (otherwise
$b \le D(z) \le B(z)$); i.e.\ the test fails. If $D(z) = b$, then
every pair $\tu{z,b'}$ of $\rep{D}$ satisfies $b' \le b$, hence
$b' \preceq b$ and $f \evord \tu{z,b'}$, so only (i) remains to be
checked.

\begin{theorem}
\label{thm:fcbo}
The procedure above visits every fixed point of $c$ exactly once.
With the children explored in the $\evord$-descending order, the fixed
points are visited in the lectic order; in particular, the
visit order extends $\subset$.
\end{theorem}

\begin{proof}
We show that the procedure is the ordinary CbO over the universe
$\tu{\E, \evord}$ with the closure operator $\hat{c}$ of
Lemma~\ref{lem:hatc}; the statement then follows from
Proposition~\ref{prop:cbo} and from the fact that the fixed points
of $\hat{c}$ are exactly the representative sets of the fixed points
of $c$ (Lemma~\ref{lem:hatc}).

Identify each node $\tu{B, e}$ of the graded procedure with the node
$\tu{\rep{B}, e}$ of the ordinary one. The roots correspond:
$\hat{c}(\emptyset) = \rep{c(\emptyset)}$. The available pairs
correspond: $b \not\le B(z)$ if{}f $f = \tu{z,b} \notin \rep{B}$.
The candidates correspond: for every $S \subseteq \E$ and
$f = \tu{z,b}$ we have
\begin{align}
\label{eq:extid}
\ext{S \cup \{f\}} = \ext{S} \cup \{{}^{b\!}/z\},
\end{align}
because the supremum defining $\ext{\cdot}$ changes only at the
attribute $z$, where it grows to $\ext{S}(z) \vee b$. Therefore,
\[
\hat{c}(\rep{B} \cup \{f\})
= \rep{c(\ext{\rep{B} \cup \{f\}})}
= \rep{c(B \cup \{{}^{b\!}/z\})}
= \rep{D}.
\]
Finally, the ordinary canonicity test for the candidate $\rep{D}$ at
$f$ is literally \eqref{eq:cantest}. The two procedures therefore
traverse isomorphic trees, and the graded one visits $D$ exactly
when the ordinary one visits $\rep{D}$.

Let us point out that the argument goes through $\ext{\cdot}$ on
purpose. The tempting identity
$\rep{B \cup \{{}^{b\!}/z\}} = \rep{B} \cup \{f\}$ is false in
general. Its left-hand side contains all pairs $\tu{z,b'}$ with
$b' \le B(z) \vee b$, and the two sides differ already for chains
(take $B(z) = 0$ and $b$ the top of a three-element chain).
Consequently, the candidate $\rep{B} \cup \{f\}$ of the ordinary CbO
is in general not a representative set. This does no harm, as
$\hat{c}$ is defined on all of $2^\E$, and the computation above never
forms $\rep{B \cup \{{}^{b\!}/z\}}$.
\end{proof}

In the intended application, we want the procedure to enumerate the
fixed points of $c_{\mathcal T}$, for a theory ${\mathcal T}$ which
is not known in advance but built during the traversal. To prove that this is sound,
we need two observations about the traversal for a \emph{fixed}
operator $c$. The first one says that every node is the closure of
the pairs added on the way to it.

\begin{lemma}
\label{lem:generators}
Let $\tu{B, e}$ be a node of the tree of the procedure for $c$ and
let $G \subseteq \E$ be the set of pairs labeling the edges of the
path from the root to the node. Then $g \evord e$ for every
$g \in G$, $G \subseteq \rep{B}$, and $B = c(\ext{G})$.
\end{lemma}

\begin{proof}
By induction along the path. At the root, $G = \emptyset$ and
$B = c(\emptyset) = c(\ext{\emptyset})$. Let the statement hold at
$\tu{B, e}$ and let $\tu{D, f}$ with $f = \tu{z,b}$ be a child, so
that $e \evords f$, $D = c(B \cup \{{}^{b\!}/z\})$, and the child's
set of added pairs is $G' = G \cup \{f\}$. Every $g \in G$ satisfies
$g \evord e \evords f$, so $g \evord f$ for all $g \in G'$. Next,
$G \subseteq \rep{B} \subseteq \rep{D}$ and $f \in \rep{D}$ (as
$b \le D(z)$), so $G' \subseteq \rep{D}$. Finally, using the
induction hypothesis $B = c(\ext{G})$ and the identity
$c(c(X) \cup X') = c(X \cup X')$ (both sides are the least closed
set containing $X \cup X'$),
\[
D = c(B \cup \{{}^{b\!}/z\})
= c(c(\ext{G}) \cup \{{}^{b\!}/z\})
= c(\ext{G} \cup \{{}^{b\!}/z\})
= c(\ext{G'}),
\]
where the last step is the identity \eqref{eq:extid}.
\end{proof}

The second observation says that the traversal explores the
\emph{positions} of its candidates in the lectic order. When the
procedure forms the candidate at a node $\tu{B, e}$ via a pair $f$,
call the crisp set
$M = (\rep{B} \cap \mathrm{pred}(f)) \cup \{f\}$ the \emph{position}
of the computation.

\begin{lemma}
\label{lem:regions}
Consider the run of the procedure for $c$ with the
$\evord$-descending exploration. The successive positions of the run
increase lectically. Moreover, if the candidate $D$ formed at
position $M$ passes the canonicity test (so that $D$ is visited),
then $M \le \rep{D} < M'$ for every later position $M'$.
Consequently, at the moment a candidate at position $M$ is formed,
the fixed points of $c$ visited so far are exactly the fixed points
$F$ with $\rep{F} < M$.
\end{lemma}

\begin{proof}
A visit $D$ at position $M$ satisfies $M \subseteq \rep{D}$ and
$\rep{D} \cap \mathrm{pred}(f) = M \setminus \{f\}$ by the canonicity
test, so $f \evords e$ for every pair $e \in \rep{D} \setminus M$,
which gives $M \le \rep{D}$ in the lectic order. For the
monotonicity of positions, it suffices to check the three kinds of
transitions between consecutive computations. (1) Next pair at the
same node: $f' \evords f$ by the descending exploration, the
positions agree below $f'$, and $f' \in M' \setminus M$, so
$M <_{f'} M'$. (2) Descent into the child $\tu{D, f}$ and its first
pair $g$ (with $f \evords g$): then
$M' = (\rep{D} \cap \mathrm{pred}(g)) \cup \{g\} \supseteq M$, and
$f \evords e$ for every pair $e \in M' \setminus M$, so
$M < M'$; moreover $g \notin \rep{D}$ gives $\rep{D} <_g M'$, which
proves $\rep{D} < M'$ for the visit $D$. (3) Return from the
subtree of a pair $f$ to the next pair $f'$ ($f' \evords f$) of the
parent $B$: every position $M''$ inside the subtree (and likewise
the representative set of every set visited inside it) satisfies
$M'' \cap \mathrm{pred}(f) = \rep{B} \cap \mathrm{pred}(f)$ and
$f \in M''$, while $f' \notin M''$ (we have
$f' \in \mathrm{pred}(f)$ and $f'$ is addable at $B$, so $f'$ is in
no set of the subtree). The first equality holds at every depth of the
subtree. Each pair $g$ added below $\tu{D,f}$ satisfies $f \evords g$,
so every canonicity test passed on the way down preserves the pairs
below $g$, in particular those below $f$, and the closed sets only
grow. Therefore, $M''$ and $M'$ agree below $f'$ and
$f' \in M'$, so $M'' <_{f'} M'$. If $B$ has no next pair, the return
continues to the nearest ancestor with a next pair, and the same
argument applies to that ancestor and to the pair whose subtree is
being left.

The last claim of the lemma follows. Every visit before the current
moment satisfies $\rep{D} < M$: by the above, $\rep{D}$ is smaller
than the position following the visit, and the positions increase up
to $M$. (For the root, which is not formed at any position, the
argument of (2) applies verbatim: its first pair $g$ satisfies
$g \notin \rep{D}$, so $\rep{D} <_g M'$.) Every fixed point $F$ not
visited yet is visited at the current or a later position $M'' \ge M$
(Theorem~\ref{thm:fcbo}), so $\rep{F} \ge M'' \ge M$.
\end{proof}

\begin{theorem}
\label{thm:lectic}
Let the procedure be run with the children explored in the
$\evord$-descending order and with the closures computed by
$c_{\mathcal T}$ \eqref{eq:ct}, where the theory ${\mathcal T}$
starts empty and is built incrementally: whenever a
visited fixed point $D$ is not an intent, the FAI
$D \Impl D^{\down\up}$ is added to ${\mathcal T}$. Then the
run visits exactly the set $\mathcal{P} \cup \Int(X,Y,I)$,
in the lectic order, and the constructed theory is the
Duquenne--Guigues basis \eqref{eq:dgbasis}.
\end{theorem}

\begin{proof}
Let $c_\ast$ denote the operator $c_{\mathcal T}$ for the full basis
${\mathcal T}$ of \eqref{eq:dgbasis}; its fixed points are exactly
$\mathcal{P} \cup \Int(X,Y,I)$ by \eqref{eq:fixpoints}. Consider the
run of the procedure for the fixed operator $c_\ast$. By
Theorem~\ref{thm:fcbo}, it visits exactly
$\mathcal{P} \cup \Int(X,Y,I)$, in the lectic order. We prove that
the incremental run is identical with it, i.e.\ the canonicity test
has the same outcomes in both runs, and the accepted candidates have
the same closures (the closures of rejected candidates may differ).
The theorem
then follows, since the incremental run visits all fixed points of
$c_\ast$ and it extends the theory exactly at the visited
non-intents, which are the pseudo-intents.

We proceed by induction on the sequence of closure computations.
The first computation is the root. Both runs start at $\emptyset$,
since no implication fires on $\emptyset$ ($L \subset \emptyset$ is
impossible, even for $L = \emptyset$, as the firing is strict), i.e.\ $c_{{\mathcal T}'}(\emptyset) = \emptyset$ for
every theory ${\mathcal T}'$. Both runs visit $\emptyset$ and extend
the theory in the same way.
Suppose that the two runs have agreed so far, so that they are at the
same node, and consider the next candidate, formed at a node
$\tu{B, e}$ of both runs via a pair $f = \tu{z,b}$;
write $Z = B \cup \{{}^{b\!}/z\}$, let $M$ be the position, ${\mathcal
T}_{\mathrm{v}}$ the current partial theory, and put
$D' = c_{{\mathcal T}_{\mathrm{v}}}(Z)$ and $D = c_\ast(Z)$. By the
induction hypothesis, the visited sets of the two runs coincide, so
by Lemma~\ref{lem:regions}
\begin{align}
\label{eq:tvinv}
{\mathcal T}_{\mathrm{v}}
= \{ P \Impl P^{\down\up} \mid P \in \mathcal{P},\ \rep{P} < M \}.
\end{align}
Since ${\mathcal T}_{\mathrm{v}}$ is a subset of the basis, and
adding implications only adds firings, we get $D' \subseteq D$.

First assume that some implication of the basis is missing for
$D'$, i.e.\ there is $P \in \mathcal{P}$ with $P \subset D'$,
$P^{\down\up} \not\subseteq D'$; note that then
$P \Impl P^{\down\up} \notin {\mathcal T}_{\mathrm{v}}$, so
$\rep{P} \not< M$ by \eqref{eq:tvinv}. We claim that $D'$ then fails
the canonicity test. Suppose it passes, i.e.\
$\rep{D'} \cap \mathrm{pred}(f) = \rep{B} \cap \mathrm{pred}(f) = M
\setminus \{f\}$. We show that then $M \subseteq \rep{P}$. This is
clear if $\rep{P} = M$; otherwise consider the $\evord$-least
element $g$ of the symmetric difference of $\rep{P}$ and $M$. If
$g \in M \setminus \rep{P}$, then $\rep{P} < M$, a contradiction
with \eqref{eq:tvinv}. Therefore, $g \in \rep{P} \setminus M$; from
$\rep{P} \subseteq \rep{D'}$ and the passed test we get $g \notin
\mathrm{pred}(f)$, and $g \neq f$ as $f \in M$; so $f \evords g$,
the sets $\rep{P}$ and $M$ agree below $g$, and $M \subseteq
\rep{P}$ follows. Now
Lemma~\ref{lem:generators} applies: the set $G$ of pairs added on
the path to $B$ satisfies $G \subseteq \rep{B} \cap \mathrm{pred}(f)
\subseteq M \subseteq \rep{P}$, so $P \supseteq \ext{G}$, and since
$P$ is $c_\ast$-closed, $P \supseteq c_\ast(\ext{G}) = B$ (the
induction hypothesis identifies $\tu{B,e}$ with a node of the
$c_\ast$-run). Together with $f \in \rep{P}$, i.e.\ $b \le P(z)$,
this gives $P \supseteq Z$, and since $P$ is also
${\mathcal T}_{\mathrm{v}}$-closed (being $c_\ast$-closed), $P
\supseteq c_{{\mathcal T}_{\mathrm{v}}}(Z) = D'$, which contradicts
$P \subset D'$. Therefore, $D'$ fails the test, and so does $D \supseteq D'$
(a failing pair of $\rep{D'} \setminus \rep{B}$ below $f$ lies in
$\rep{D}$ as well); both runs reject, and a rejected candidate
leaves no trace, so the runs still agree.

In the remaining case no implication of the basis is missing for
$D'$: then $D'$ is $c_\ast$-closed, and $Z \subseteq D' \subseteq D$
gives $D' = D$. The two runs compute the same closure, the test has
the same outcome, and if it passes, both visit $D = D'$ and extend
the theory in the same way (the check $D \neq D^{\down\up}$ does not
depend on the theory). The induction is complete.
\end{proof}

\begin{remark}
\label{rem:orderchoice}
Let us summarize which properties of $\evord$ are actually used.
Theorem~\ref{thm:fcbo} needs $\evord$ to be \emph{some} fixed linear
order on $\E$. Theorem~\ref{thm:lectic} needs the visit order to
extend $\subset$, which the $\evord$-descending exploration
guarantees; our proof in fact uses the finer structure of the lectic
order (Lemma~\ref{lem:regions}) to control also the closures
computed for the \emph{rejected} candidates. The lectic order is
also the link to graded NextClosure \cite[Alg.~2]{BeVy:ADG2}, which
is driven by it: for a linear $\lat$, the lexicographic order of
\cite[proof of Thm.~10]{BeVy:ADG2}, in which $B_1 < B_2$ if{}f
$B_1(y) < B_2(y)$ for the most significant attribute $y$ at which
they differ, coincides with the lectic order of the representative
sets, the attribute $1$ being the most significant one (the
numbering in \cite{BeVy:ADG2} is reversed).
Finally, putting higher degrees first within an
attribute
ensures that $f \evords e$ for every pair $e \neq f$ of the ideal
$\{\tu{z,b'} \mid b' \le b\}$ of an added pair $f = \tu{z,b}$, so a
candidate never fails the test merely by its own ideal, while any
overshoot above $b$ yields a pair $e$ with $e \evords f$, which is
detected (Observation~\ref{obs:cantest}). The correctness of the
procedure of Section~\ref{sec:fcbo} does not depend on this choice,
but Observation~\ref{obs:cantest}, the skipping of incomparable
degrees in Section~\ref{sec:mainloop}, and the early stop of
Algorithm~\ref{alg:glc} through \eqref{eq:candprefix} do.
These three need only that higher degrees come first within each
attribute, i.e.\ that $a \succ b$ implies
$\tu{y,a} \evords \tu{y,b}$. The order of the attributes and the
interleaving of their pairs are irrelevant. Therefore, the results of
Sections~\ref{sec:fcbo}--\ref{sec:pruning} hold for every linear
order $\evord$ on $\E$ with this property; we call such orders
\emph{admissible}. Besides \eqref{eq:evord} (\emph{attribute-major}),
an example is the \emph{level-major} order, in which all pairs with the
highest degree come first, followed by all pairs with the next degree,
and so on. In a general admissible order, the pairs of one attribute
need not be consecutive. Condition~(i) of
Observation~\ref{obs:cantest} then reads $d \le D(w)$ if{}f
$d \le B(w)$ for every pair $\tu{w,d} \evords f$ with $w \neq z$, and
in Corollary~\ref{cor:degskip}~(i) the hypothesis
$e \evords g'$ must be checked, since it no longer follows from
$w < z$. Our implementation therefore keeps the last failure of each
attribute, not only the last failure in the node. For an order other
than \eqref{eq:evord}, the lectic order is not the lexicographic order
of \cite{BeVy:ADG2}, so GLinCbO and the graded NextClosure enumerate
the fixed points in different orders. Both still compute the
Duquenne--Guigues basis, which is unique. The effect of the order on
the computation is evaluated in Section~\ref{sec:results}.
\end{remark}

\begin{figure}[t]
\centering
\begin{tikzpicture}[scale=1.0]
\fill[black!15] (0,0) rectangle (1,1);
\fill[black!15] (1,0) rectangle (2,2);
\draw[black!60] (0,0) grid (2,2);
\draw[very thick] (0,1) -- (1,1) -- (1,2) -- (2,2);
\node at (0.5,0.5) {\scriptsize $\tu{1,\frac12}$};
\node at (0.5,1.5) {\scriptsize $\tu{1,1}$};
\node at (1.5,0.5) {\scriptsize $\tu{2,\frac12}$};
\node at (1.5,1.5) {\scriptsize $\tu{2,1}$};
\node[left] at (-0.05,0.5) {\scriptsize $\frac12$};
\node[left] at (-0.05,1.5) {\scriptsize $1$};
\node[below] at (0.5,-0.05) {\scriptsize $y=1$};
\node[below] at (1.5,-0.05) {\scriptsize $y=2$};
\end{tikzpicture}
\hspace{4mm}
\begin{tikzpicture}[
  scale=1.0,
  n/.style={font=\scriptsize, inner sep=2pt},
  f/.style={font=\tiny, inner sep=2pt, text=black!55, align=center},
  e/.style={font=\tiny, text=black!70}
]
\node[n] (root) at (3.1,2.9) {$1{:}\,(0,0)$};
\node[n] (A) at (0.4,1.6) {$2{:}\,(0,\frac12)$};
\node[f] (F1) at (1.9,1.6) {$(0,1)\to(\frac12,1)$\\ prefix $\times$};
\node[n] (B) at (3.4,1.6) {$3{:}\,(\frac12,0)$};
\node[n] (C) at (5.5,1.6) {$5{:}\,(1,0)$};
\node[f] (F2) at (2.4,0.3) {$(\frac12,\frac12)\to(\frac12,1)$\\ overshoot $\times$};
\node[n] (D) at (4.1,0.3) {$4{:}\,(\frac12,1)$};
\node[f] (F3) at (5.6,0.3) {$(1,\frac12)\to(1,1)$\\ overshoot $\times$};
\node[n] (E) at (7.1,0.3) {$6{:}\,(1,1)$};
\draw (root) -- (A) node[e,midway,above left=-1pt] {$\tu{2,\frac12}$};
\draw (root) -- (F1) node[e,pos=0.72,right=2pt] {$\tu{2,1}$};
\draw (root) -- (B) node[e,midway,right=1pt] {$\tu{1,\frac12}$};
\draw (root) -- (C) node[e,midway,above right=-1pt] {$\tu{1,1}$};
\draw (B) -- (F2) node[e,midway,left=1pt] {$\tu{2,\frac12}$};
\draw (B) -- (D) node[e,midway,right=1pt] {$\tu{2,1}$};
\draw (C) -- (F3) node[e,midway,left=1pt] {$\tu{2,\frac12}$};
\draw (C) -- (E) node[e,midway,right=1pt] {$\tu{2,1}$};
\end{tikzpicture}
\caption{Left: the representative set $\rep{B}$ (shaded) of
$B = (\frac12,1)$ from Example~\ref{ex:run}, i.e.\ the area under the
membership function of $B$ (thick line). Right: the CbO tree of the
run in Example~\ref{ex:run}. Edges are labeled by the added pairs.
The gray leaves are the candidates rejected by the canonicity test,
shown with their closures and the reasons for the rejection. The
numbers give the visit order, which is the lectic
order.}
\label{fig:example}
\end{figure}
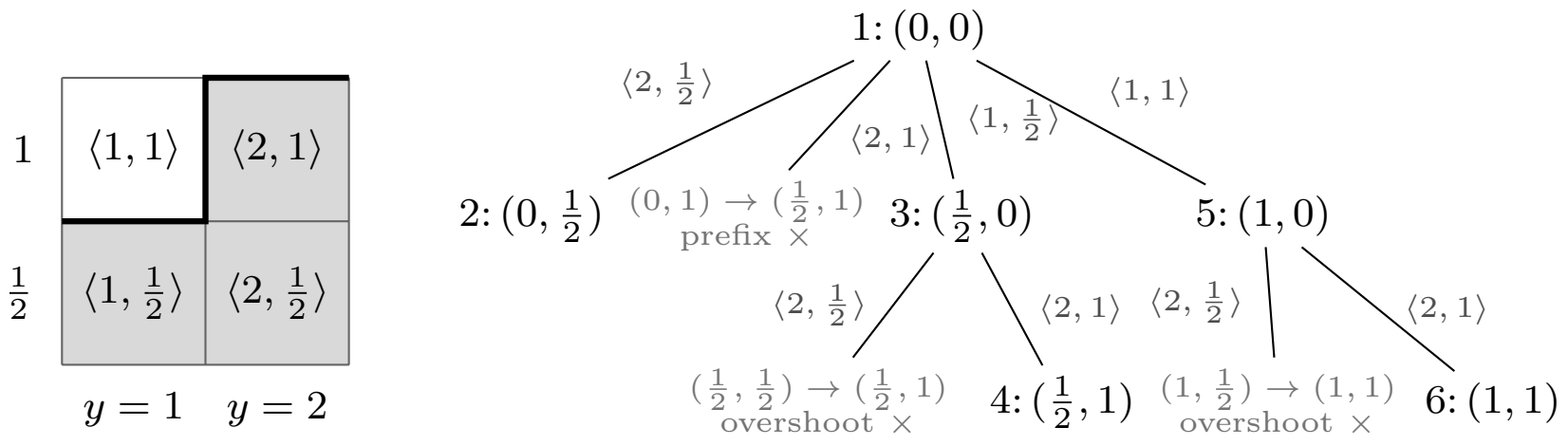

\begin{example}
\label{ex:run}
Let $\lat$ be the three-element chain with the \L{}ukasiewicz
operations, i.e.\ $\Lc = \{0, \frac12, 1\}$. Note that the G\"odel
operations give the same result by Remark~\ref{rem:orderonly}.
Consider the $\lat$-context with the objects $a, b, c$ and the attributes $1$
and $2$ given by the table
\[
\begin{array}{c|cc}
I & 1 & 2 \\
\hline
a & 1 & 0 \\
b & \frac12 & 1 \\
c & 0 & 0
\end{array}
\]
and write $\lat$-sets of attributes as vectors of degrees in round
parentheses, e.g.\ $(\frac12, 1)$ for $B$ with $B(1) = \frac12$ and
$B(2) = 1$; the angle brackets $\tu{y,a}$ remain reserved for the
attribute--degree pairs. The universe of pairs is
$\E = \{\tu{1,1},\allowbreak \tu{1,\frac12},\allowbreak \tu{2,1},\allowbreak
\tu{2,\frac12}\}$, ordered by
$\tu{1,1} \evords \tu{1,\frac12} \evords \tu{2,1} \evords
\tu{2,\frac12}$; Figure~\ref{fig:example} (left) shows the
representative set of $(\frac12,1)$.

By \eqref{eq:rowmeet}, the intents are the meets of the object rows:
\[
\Int(X,Y,I) = \{(0,0),\ (\tfrac12,0),\ (1,0),\ (\tfrac12,1),\ (1,1)\}.
\]
The only pseudo-intent is $(0,\frac12)$. It is not an intent, its
intent is $(0,\frac12)^{\down\up} = (\frac12,1)$ (the only row
containing $(0,\frac12)$ is that of $b$), and \eqref{eq:psint} puts
no further condition on it, as there is no smaller pseudo-intent.
Therefore, the Duquenne--Guigues basis is the single FAI
$(0,\frac12) \Impl (\frac12,1)$. Every other non-intent contains
$(0,\frac12)$ but not its intent, so it is neither a pseudo-intent
\eqref{eq:psint} nor a fixed point of $c_{\mathcal T}$.

Figure~\ref{fig:example} (right) shows the run of the above procedure
for $c = c_{\mathcal T}$ with ${\mathcal T}$ built on the fly
(Theorem~\ref{thm:lectic}). The root is
$c_{\mathcal T}(\emptyset) = (0,0)$, an intent. Its first child, via
the pair $\tu{2,\frac12}$, is the pseudo-intent $(0,\frac12)$ (at
this moment ${\mathcal T}$ is still empty, so the closure adds
nothing), and the FAI $(0,\frac12) \Impl (\frac12,1)$ is added to
${\mathcal T}$. All three canonicity failures of the run are caused
by this FAI. The candidate $(0,1)$ closes to $(\frac12,1)$, i.e.\
attribute $1$ has grown and the pair $\tu{1,\frac12} \evords \tu{2,1}$
was added; this is a prefix violation, case (i) of
Observation~\ref{obs:cantest}. The candidates $(\frac12,\frac12)$ and
$(1,\frac12)$ close to $(\frac12,1)$ and $(1,1)$, respectively. In
both cases, the degree at attribute $2$ overshoots the added degree
$\frac12$, which is case (ii) of Observation~\ref{obs:cantest}.
Each of the six fixed points of $c_{\mathcal T}$ is visited exactly
once, in the lectic order. The closed set $(\frac12,1)$ is computed
three times but visited only once, via its canonical generation
from $(\frac12,0)$ by the pair $\tu{2,1}$. Note that the whole
computation used only the order of $\Lc$, i.e.\ the operations $\otimes$
and $\to$ were never applied.
\end{example}

\section{LinCbO in the graded setting}
\label{sec:lincbo}

We now describe the algorithm. Following LinCbO
\cite{JaKoKr:LinCbO}, the closure operator $c_{\mathcal T}$ is
implemented by a LinClosure-style procedure with attribute counters.
Following Belohlavek \& Vychodil's GLinClosure \cite{BeVy:GLinClosure},
the graded premises are handled by sorted attribute lists. The strict
subsethood required by \eqref{eq:ct} holds automatically whenever an
attribute counter reaches zero. Consequently, unlike in
\cite{BeVy:GLinClosure}, no bookkeeping is needed for it
(Proposition~\ref{prop:strictfree} below).

\subsection{Data structures}
The algorithm maintains the following state (cf.\ the T-structure of
\cite{BeVy:GLinClosure}):
\begin{itemize}
\item $D$ is the closure being constructed;
\item $\mathit{count}[L \Impl R]$ is the number of attributes
$y \in \supp(L)$ with $L(y) \not\le D(y)$, where an increase of $D(y)$
takes effect when its pairs are processed from the queue $Z$ below;
\item $\mathit{list}[y]$ is the list of FAIs $L \Impl R \in {\mathcal T}$
with $L(y) > 0$, sorted by $L(y)$ in ascending order;
a position marker within the list replaces the SKIP flags of
\cite{BeVy:GLinClosure}, i.e.\ all FAIs before the marker have already
been counted down for $y$;
until Section~\ref{sec:glcnonlin}, we assume that $\lat$ is linear,
so the FAIs with $L(y) \le D(y)$ form a prefix of $\mathit{list}[y]$
and the marker separates this prefix from the rest;
\item $Z$ is the queue of pairs $\tu{y,a}$ \emph{waiting for update},
meaning that $D(y)$ has increased to at least $a$.
\end{itemize}

\subsection{Strict subsethood comes for free}
\label{sec:strictfree}
The operator \eqref{eq:ct} fires an implication $L \Impl R$ only on
\emph{strict} supersets of $L$, while a zero attribute counter
witnesses only $L \subseteq D$. GLinClosure \cite{BeVy:GLinClosure}
therefore tests the strictness via fuzzy-set cardinalities
($\card(L) < \card(D)$ for a fixed injective monotone map of $\Lc$
into $[0,1]$) and handles the equality case $L = D$ by the
\emph{waitlist}. Such an implication must not fire now, but it must
fire later if $D$ grows, so its right-hand side is parked. We show
that in our computation the equality case does not occur at all, so
both may be omitted. The reason is a property of the lectic
enumeration, which does not depend on the way the closure is
computed: every premise of the current theory precedes the position
of the candidate in the lectic order, whereas every intermediate
value of $D$ contains this position.

Let us also describe the early stop, which is used by the algorithm
presented in Section~\ref{sec:glces} below. Recall that in the CbO
tree, the closure $D$ of a candidate is computed only to be checked by
the canonicity test \eqref{eq:cantest} and discarded if the test
fails. As in LinCbO \cite{JaKoKr:LinCbO}, we merge the two steps.
During the computation of the closure, $D$ only grows. Therefore, as
soon as a pair $e \evords f$ enters $D$, where $f$ is the last added
pair, the resulting closure is known to fail the test, and the
computation may be aborted. We call this the \emph{early stop}, and
we say that a run of Algorithm~\ref{alg:glc} \emph{fails} if it is
aborted in this way. Algorithm~\ref{alg:glc} is invoked by the main
loop, Algorithm~\ref{alg:flincbo}, once for each candidate, with the
last added pair $f$ as an argument.

\begin{proposition}
\label{prop:strictfree}
Consider a run of Algorithm~\ref{alg:glc} invoked by
Algorithm~\ref{alg:flincbo} for the candidate formed at a node with
the closed set $D_0$ via the pair $f = \tu{z,b}$, i.e.\ with the
input $B = D_0 \cup \{{}^{b\!}/z\}$. Suppose that, up to this run,
Algorithm~\ref{alg:flincbo} has coincided with the incremental
procedure of Theorem~\ref{thm:lectic}, i.e.\ it has visited the same
sets and built the same theory. Whenever $\mathit{count}[L \Impl R]$
reaches zero, we have $L \subset D$. This holds regardless of whether
the run fails later, and also without the early stop.
\end{proposition}

\begin{proof}
A zero counter gives $L \subseteq D$. Let
$M = (\rep{D_0} \cap \mathrm{pred}(f)) \cup \{f\}$ be the position of
the candidate. By the hypothesis, the current theory is the theory
of the incremental procedure at this position, so
$\rep{L} < M$ by \eqref{eq:tvinv}. On the other hand, $D$ contains
the input $B$ at every moment of the run, so
$M \subseteq \rep{B} \subseteq \rep{D}$, and hence
$M \le \rep{D}$, since $S \subseteq S'$ implies $S \le S'$ in the
lectic order. Therefore $\rep{L} \neq \rep{D}$, i.e.\ $L \neq D$, and
$L \subset D$.
\end{proof}

Note that the hypothesis of Proposition~\ref{prop:strictfree} refers
only to the computation preceding the run. It is discharged by
induction on the course of the computation in the proof of
Theorem~\ref{thm:algcorrect}. The same argument shows that the
equality case does not occur in the graded NextClosure either
(Section~\ref{sec:impl}); the observation is thus a property of the
lectic enumeration of the basis rather than of GLinCbO.

\begin{remark}
In contrast, GLinClosure as a general-purpose procedure (an
arbitrary theory and an arbitrary input) does need the cardinalities
and the waitlist. There, the premises need not precede the input
lectically and the equality case is real. An implementation may keep
the equality check as an assertion; our prototype does so in its
correctness checks (Section~\ref{sec:impl}).
\end{remark}

\subsection{GLinClosure with early stop}
\label{sec:glces}
Algorithm~\ref{alg:glc} computes the least fixed point of
$c_{\mathcal T}$ above the input $B$. Passing the last added pair
$f = \tu{z,b}$, it incorporates the early stop described in
Section~\ref{sec:strictfree}, i.e.\ whenever a pair $e \evords f$ is
about to be added to $D$, the computation fails. By
Observation~\ref{obs:cantest}, this covers both the
prefix violation (an attribute $w < z$ increased) and the overshoot
($D(z)$ increased above $b$).
Line~3 fires the FAIs whose counters are zero right after the
initialization. These are the FAIs added to ${\mathcal T}$ since the
parent's run whose premises are contained in the parent's closed set
$D_0$. There is at most one such FAI, namely
$D_0 \Impl D_0^{\down\up}$ if $D_0$ is a pseudo-intent (for
$D_0 = \emptyset$, the FAI with the empty premise). Indeed, every
other FAI added since the parent's run has as its premise a set
visited in the subtree of $D_0$, i.e.\ a strict superset of $D_0$.
Since the counters of these FAIs are zero already after the
initialization, they never reach zero in the loop, so without
line~3 they would never fire. Note that these firings are strict, as
$L \subseteq D_0 \subset B$, and that at the root ${\mathcal T}$ is
still empty. In the loop, only the pairs which are new in $D$ enter
the queue $Z$, so every pair is processed at most once. (The prototype
stores in $Z$ the increments of $D$, i.e.\ an attribute with its old
and new degree, which represent the new pairs at that attribute.)

\begin{algorithm}[t]
\DontPrintSemicolon\LinesNumbered
\SetKwInOut{Input}{input}\SetKwInOut{Output}{output}
\SetKwProg{Fn}{def}{\string:}{}
\SetKwFunction{GLC}{GLinClosureES}

\Fn{\GLC{$B$, $f$, $\mathit{state}$}}{
\Input{$B$ -- $\lat$-set to be closed;
$f$ -- last pair added to $B$;\\
$\mathit{state}$ -- the parent's closed set $D_0$ and the counters
inherited from the parent node (empty at the root)}
\medskip
$D \gets B$;\quad
copy $\mathit{count}$ from $\mathit{state}$ and set the markers to
$D_0$; initialize the counters of the FAIs not covered by
$\mathit{state}$ w.r.t.\ $D_0$\;
$Z \gets \rep{B} \setminus \rep{D_0}$\;
\lForEach{$L \Impl R$ initialized at line~1 with $\mathit{count}[L \Impl R] = 0$}{fire
$L \Impl R$ as at lines 9--11}
\While{$Z \neq \emptyset$}{
  pop $\tu{m,a}$ from $Z$\;
  \For{$L \Impl R \in \mathit{list}[m]$ from the marker,
  while $L(m) \le a$}{
    advance the marker;\quad
    $\mathit{count}[L \Impl R] \gets \mathit{count}[L \Impl R] - 1$\;
    \If{$\mathit{count}[L \Impl R] = 0$}{
      $N \gets \rep{D \cup R} \setminus \rep{D}$
      \tcp*{new pairs; $L \subset D$ holds by Proposition~\ref{prop:strictfree}}
      \lIf{$e \evords f$ for some $e \in N$}{\Return{fail at the first such $e$ found}}
      $Z \gets Z \cup N$;\quad
      $D \gets D \cup R$\;
    }
  }
}
\Return{$\tu{D, \mathit{state}'}$ with $\mathit{state}' = \tu{D, \mathit{count}}$}
}
\caption{GLinClosure with early stop and reused counters\label{alg:glc}}
\end{algorithm}

\subsection{The main loop}
\label{sec:mainloop}
Algorithm~\ref{alg:flincbo} is the graded LinCbOStep; we call the
resulting algorithm GLinCbO. The pairs are
explored in descending order with respect to $\evord$; by
Theorem~\ref{thm:fcbo}, this yields the lectic enumeration and thus
makes the incremental construction of the basis correct
(Theorem~\ref{thm:lectic}).
Compared to the procedure of Section~\ref{sec:fcbo}, the loop skips
the pairs $g = \tu{w,d}$ with $d \not\le D(w)$ and $D(w) \not\le d$,
which exist only for a non-linear $\lat$. Their candidates fail the
canonicity test regardless of the closure (the same observation is
used for concept lattices in \cite[proof of Thm.~1]{LoOjMoBe:FCbO}).
Since $D(w) \vee d > d$,
the pair $\tu{w, D(w) \vee d}$ lies in
$\rep{D \cup \{{}^{d\!}/w\}} \cap \mathrm{pred}(g)$ but not in
$\rep{D}$. For the remaining pairs, the pairs of
$\rep{D \cup \{{}^{d\!}/w\}} \setminus \rep{D}$ are pairs
$\tu{w,d'}$ with $d' \le d$, and none of them lies in
$\mathrm{pred}(g)$. Therefore,
\begin{align}
\label{eq:candprefix}
\rep{D \cup \{{}^{d\!}/w\}} \cap \mathrm{pred}(g)
= \rep{D} \cap \mathrm{pred}(g),
\end{align}
i.e.\ the input of Algorithm~\ref{alg:glc} agrees with the parent below
the last added pair. The early stop of Algorithm~\ref{alg:glc}, which
inspects only the pairs added by the firings, relies on this.

\begin{algorithm}[t]
\DontPrintSemicolon\LinesNumbered
\SetKwInOut{Input}{input}\SetKwInOut{Output}{output}
\SetKwProg{Fn}{def}{\string:}{}
\SetKwFunction{FStep}{GLinCbOStep}
\SetKwFunction{GLC}{GLinClosureES}

\Fn{\FStep{$B$, $f$, $\mathit{state}$}}{
\Input{$B$ -- $\lat$-set; $f = \tu{z,b}$ -- last added pair; $\mathit{state}$ -- inherited counters}
\medskip
$\tu{D,\mathit{state}'} \gets \GLC{$B$, $f$, $\mathit{state}$}$\;
\lIf{\GLC{} returned fail}{\Return}
$C \gets D^{\down\up}$\;
\lIf{$C \neq D$}{${\mathcal T} \gets {\mathcal T} \cup \{D \Impl C\}$}
\For{pairs $g = \tu{w,d}$ with $f \evords g$ and $D(w) < d$,
in the $\evord$-descending order}{
\FStep{$D \cup \{{}^{d\!}/w\}$, $g$, $\mathit{state}'$}\;
}
}
\medskip
\FStep{$\emptyset$, $\bot$, $\emptyset$}

\caption{GLinCbO, simplified\label{alg:flincbo}}
\end{algorithm}

\subsection{Reuse of attribute counters}
\label{sec:reuse}
In LinCbO \cite[Sec.~3.3]{JaKoKr:LinCbO}, LinClosure does not
initialize the attribute counters from scratch: when descending from a
node with the closed set $D_0$ and theory ${\mathcal T}_0$ to a child
computing the ${\mathcal T}$-closure of a superset $B \supseteq D_0$
(with ${\mathcal T}_0 \subseteq {\mathcal T}$), the counters stored at
the end of the parent's run are copied and only the \emph{new}
attributes ($B \setminus D_0$) and the \emph{new} implications
(${\mathcal T} \setminus {\mathcal T}_0$) are handled.

The same scheme applies in the graded setting, with the inherited
state consisting of the counters \emph{and} the list markers. Both are
monotone along a path of the CbO tree, which is what makes the
inheritance sound. The closure only grows along the path, so for each
FAI, each attribute $y \in \supp(L)$ is counted down at most once on
the whole path, i.e.\ the counters only decrease. For the same reason,
the position of the marker in the sorted list $\mathit{list}[y]$
(which separates the prefix of the FAIs with $L(y) \le D(y)$, see
Section~\ref{sec:lincbo}) only advances.
On descent, the child receives a copy of the parent's counters and
markers (copy-on-descend), initializes the counters of the FAIs added
to ${\mathcal T}$ since the parent's run w.r.t.\ the parent's closed
set $D_0$, i.e.
\[
\mathit{count}[L \Impl R] \gets
|\{ y \in \supp(L) \mid L(y) \not\le D_0(y) \}|,
\]
and inserts these FAIs into the sorted lists; an entry with
$L(y) \le D_0(y)$ is inserted before the marker, consistently with its
being counted already. The lists are shared by all nodes, so a marker
is stored by its value, i.e.\ by the degree up to which the list has
been passed, and not by an index. An insertion then does not
invalidate the markers stored in the states of the ancestors.
In fact, the parent's run has processed all pairs of $\rep{D_0}$, so
the marker of $\mathit{list}[y]$ inherited by the child stands at
$D_0(y)$. The inherited markers are thus determined by $D_0$ and need
not be stored; the inherited state reduces to the counters.
The queue $Z$ is initialized with the new
pairs only, i.e.\ the pairs of $\rep{B} \setminus \rep{D_0}$.
Note that the initialization must use $D_0$ and not $B$. The pairs of
$\rep{B} \setminus \rep{D_0}$ are going to be processed by the
queue, so they must not be pre-counted. No attribute is processed
twice, so no analogue of the SKIP flags of \cite{BeVy:GLinClosure}
is needed for the inherited part.

\paragraph{Improvements of Bazhanov \& Obiedkov}
The improvements of Bazhanov \& Obiedkov \cite{BaOb}, which were
incorporated into LinCbO \cite[Sec.~3.2]{JaKoKr:LinCbO}, port to the
graded setting, since the intent $C = D^{\down\up}$ of a newly found
pseudo-intent $D$ is the least $c_{\mathcal T}$-closed set strictly
containing $D$. That is, if $C$ passes the canonicity test with
respect to the same last pair, the traversal may jump directly to
$C$, and otherwise the subtree may be left immediately. We do not
elaborate on them, and our prototype does not implement them.

\subsection{Correctness of the algorithm}
\label{sec:correctness}

\begin{theorem}
\label{thm:algcorrect}
Algorithm~\ref{alg:flincbo} terminates and, upon termination, the
constructed theory ${\mathcal T}$ is the Duquenne--Guigues basis of
$\tu{X,Y,I}$.
\end{theorem}

\begin{proof}
The algorithm terminates, since every run of Algorithm~\ref{alg:glc} processes
each of the finitely many pairs at most once and decrements finitely
many counters, and every recursive call of
Algorithm~\ref{alg:flincbo} adds a pair $f'$ with $f \evords f'$,
where $f$ is the previously added pair, so the recursion depth is at most $|\E|$ and the tree is
finite.

For the main claim, we verify that the algorithm implements the
incremental procedure of Theorem~\ref{thm:lectic}. That is, every completed
run of Algorithm~\ref{alg:glc} returns
$c_{{\mathcal T}}(B)$ for the current theory, a run fails exactly
when the procedure rejects the candidate, and the visits and theory
updates coincide.

We proceed in four steps. First, consider a run of Algorithm~\ref{alg:glc} from scratch (empty
inherited state), ignore the early stop, and suppose that every
firing in it is strict, i.e.\ $L \subset D$ at the moment
$\mathit{count}[L \Impl R]$ reaches zero. The run maintains the
following invariants: every pair of $\rep{D}$ is either already
processed or present in the queue $Z$, and no pair is processed
twice; for every FAI and every $y \in \supp(L)$, the marker of
$\mathit{list}[y]$ has passed $L \Impl R$ if{}f $L(y)$ is less than
or equal to the join of the degrees of the processed pairs at $y$ (here the
linearity of $\lat$ is used: the entries with $L(y) \le a$ form a
prefix of the sorted list; the marker never moves back, so a pair
$\tu{y,a}$ processed after a pair $\tu{y,a'}$ with $a < a'$ changes
nothing); and $\mathit{count}[L \Impl R]$ is the
number of attributes $y \in \supp(L)$ not yet passed. The
invariants are preserved by the processing of a single pair, and
they imply: the counter reaches zero exactly when $L \subseteq D$
with all witnessing pairs processed. Upon termination ($Z =
\emptyset$), all pairs of $\rep{D}$ are processed, so the counter of
every FAI with $L \subseteq D$ has reached zero and the FAI has
fired, so $D$ contains the right-hand sides of all FAIs with
$L \subseteq D$ and is closed under the step $Z \mapsto Z^{\mathcal T}$
of \eqref{eq:ct}. By the assumed strictness, every firing added the
right-hand side of an FAI with $L \subset D' \subseteq c_{\mathcal T}(B)$
for the then current $D'$, so also $D \subseteq c_{\mathcal T}(B)$.
Therefore, $D = c_{\mathcal T}(B)$.

Second, consider the inherited state. The argument of the first step
does not depend on the order in which the pairs of $Z$ are processed,
so we may consider the from-scratch run on $B$ with the current theory
that processes the pairs of $\rep{D_0}$ first.
By the monotonicity arguments of
Section~\ref{sec:reuse}, the counters and markers stored at the end
of the parent's run on $D_0$ with theory ${\mathcal T}_0$ are
exactly the counters and markers of this run at the moment when
precisely the pairs of $\rep{D_0}$ have been processed: the markers and counters over ${\mathcal T}_0$
agree by definition, and the FAIs of
${\mathcal T} \setminus {\mathcal T}_0$ are initialized w.r.t.\
$D_0$, i.e.\ as if their counters existed from the start of that
partial processing. In the from-scratch run, the FAIs over
${\mathcal T}_0$ whose counters have reached zero by that moment have
fired with right-hand sides contained in $D_0 \subseteq B$, so they
have not changed $D$ (their premises differ from $D_0$, which had not
been visited when ${\mathcal T}_0$ was current, so they are strict
subsets of the $c_{{\mathcal T}_0}$-closed set $D_0$).
The FAIs of ${\mathcal T} \setminus
{\mathcal T}_0$ fired by that moment are exactly those with zero
counters, as their premises are contained in $D_0$; line~3 fires them.
After line~3 and the initialization of $Z$ with
$\rep{B} \setminus \rep{D_0}$ and the pairs added at line~3, the two
runs are thus in the same state up to the order of $Z$. Consequently,
the result is again $c_{\mathcal T}(B)$.

Third and fourth, we prove the remaining two claims by a simultaneous
induction on the course of the computation. The induction hypothesis
at a given moment is the following: every firing so far has been
strict, every completed run has returned the exact closure, every run
has failed exactly when the procedure rejected the candidate, and the
traversal has coincided with the incremental procedure. We show that
the next event preserves it.

Third, the next firing is strict. A firing at line~3 is strict by
construction, as $L \subseteq D_0 \subset B$. Otherwise, a counter has
just reached zero in a run that has not failed (a failed run stops
and is discarded together with its state). By the induction
hypothesis, the hypotheses of Proposition~\ref{prop:strictfree} are
satisfied at this moment, and the proposition gives $L \subset D$.
Consequently, by the first two steps, a run which completes returns
$c_{\mathcal T}(B)$.

Fourth, the early stop reproduces the canonicity test. The pairs of
$\rep{D} \setminus \rep{B}$ enter $D$ only through the sets $N$
(at line~3 or in the loop), so the run fails if{}f some pair
$e$ with $e \evords f$ is about to enter, i.e.\ if{}f
$\rep{c_{\mathcal T}(B)} \cap \mathrm{pred}(f) \neq \rep{B} \cap
\mathrm{pred}(f)$. By \eqref{eq:candprefix}, the right-hand side
equals $\rep{D_0} \cap \mathrm{pred}(f)$ for the parent's closed set
$D_0$, so this is exactly the failure of \eqref{eq:cantest}. Note that
the offending pair indeed lies in the full closure, since all firings
up to the failure are strict by the third step, so
$N \subseteq \rep{c_{\mathcal T}(B)}$.

The candidates skipped by the loop of Algorithm~\ref{alg:flincbo}
fail \eqref{eq:cantest} regardless of the closure (see the discussion
of \eqref{eq:candprefix}), so the procedure rejects them as well.
Hence the next event preserves the induction hypothesis.

Altogether, Algorithm~\ref{alg:flincbo} computes the closures
$c_{\mathcal T}(B \cup \{{}^{b\!}/z\})$, rejects the candidates
failing \eqref{eq:cantest}, visits the others, and extends
${\mathcal T}$ at the visited non-intents. This is the procedure
of Theorem~\ref{thm:lectic}, whose conclusion completes the proof.
\end{proof}

\begin{remark}
Theorem~\ref{thm:algcorrect} also holds with the pruning of
Section~\ref{sec:pruning}, which only skips computations whose outcome
is known in advance, and for the variants of
Section~\ref{sec:glcnonlin}, with the marker invariant of the first
step replaced by its per-chain counterpart, or, for the degree buckets
and the pair counters, simply by the invariant that
$\mathit{count}[L \Impl R]$ is the number of attributes
$y \in \supp(L)$ with $\tu{y,L(y)}$ not yet processed (of pairs of
$\rep{L}$ not yet processed, respectively). Since every pair is
processed at most once, these invariants do not depend on the
linearity of $\lat$.
\end{remark}

\subsection{Complexity}
\label{sec:complexity}
Let $V = |\mathcal{P} \cup \Int(X,Y,I)|$ be the number of visited
fixed points and
$s({\mathcal T}) = \sum_{L \Impl R \in {\mathcal T}}
(|\supp(L)| + |\supp(R)|)$
the size of the basis. Recall that $n = |Y|$ and $k = |\Lc|$, so
$|\E| = n(k-1)$. All bounds refer to the final theory, which bounds
every intermediate one. We assume that $\lat$ is given by
precomputed tables of $\le$ and $\vee$, and, for every $a \le c$, by
the list of the degrees in $\{d \mid d \le c, d \not\le a\}$; these
take $O(k^3)$ time and space once. Then a firing which raises
$D(y)$ from $a$ to $c = a \vee R(y)$ enumerates the new pairs of $N$
at $y$ in time proportional to their number, so the computation of
$N$ costs $O(|\supp(R)| + |N|)$. For a chain, the lists are
intervals and need no table.

A single run of Algorithm~\ref{alg:glc} from scratch takes
$O(nk + s({\mathcal T}))$ time: at most $|\E| = n(k-1)$ pairs are
processed (and enumerated in the sets $N$), each entry of each sorted
list is passed by its marker at most once, each counter is
decremented at most $|\supp(L)|$ times, and each FAI fires at most
once, contributing $O(|\supp(R)|)$; the early stop can only decrease
this. A visit additionally costs
$O(n|X|)$ for the computation of $D^{\down\up}$ and $O(|\supp(L)|)$
for the insertion of the new FAI into the degree buckets of
Section~\ref{sec:glcnonlin}.

For the whole traversal, a visited node has at most $|\E|$ children
candidates, so the total number of closure computations is at most
$V \cdot |\E|$. With the counter reuse, every candidate pays
$O(|{\mathcal T}| + n)$ for the copy of the inherited state (this is
what our prototype does; an undo log would reduce this cost to the
work actually done by the run); in
exchange, along one root-to-leaf path the list entries are passed
and the counters decremented only as many times as in a
\emph{single} from-scratch run. The amortized time per visited
fixed point is therefore
\[
O\bigl(\, |\E| \cdot (nk + s({\mathcal T}) + |{\mathcal T}|)
+ n|X| \,\bigr),
\]
and the same bound holds for the time delay, i.e.\ the time between
two consecutive visits. This does not bound the delay between two
output FAIs, as arbitrarily many intents may be visited between two
consecutive pseudo-intents.
Indeed, let the path from the root to the
last visited node be labeled by the pairs $e_1 \evords \dots \evords
e_m$ and put $e_0 = \bot$. Before the next visit, the traversal forms
the candidates of this node via the pairs $g$ with $e_m \evords g$
and, after returning to the node reached via $e_i$, the candidates via
the pairs $g$ with $e_i \evords g \evords e_{i+1}$. These sets of
pairs are pairwise disjoint, so at most $|\E|$ candidates are formed
between two visits. In this sense, the traversal is the graded
NextClosure over the pairs, which tries up to $|\E|$ candidates per
successor (instead of the $n$ candidates of \cite[Alg.~2]{BeVy:ADG2}),
equipped with the inherited counter states and the pruning.
Our bounds are polynomial in the combined size of the input and the
basis, not in the size of the input.
Note that the pseudo-intents alone cannot be
enumerated in the lectic order with polynomial delay unless
$\mathrm{P} = \mathrm{NP}$ \cite{DiSe:Complexity}; this result
concerns the pseudo-intents without the intents, so it does not
directly apply to the delay between two visits bounded above.
Since every right-hand
side is non-empty, $|{\mathcal T}| \le s({\mathcal T})$, so the
$|{\mathcal T}|$ term does not change the bound. Note that the counter
reuse does not improve this worst-case bound; its benefit is the
saving along the paths. For a linear $\lat$, the baseline (graded
NextClosure with GLinClosure) finds a successor by at most $n$
from-scratch closures, one per attribute (Section~\ref{sec:impl}),
each of cost $O(nk + s({\mathcal T}))$; cf.\
\cite[Rem.~5(3)]{BeVy:ADG2}. Its time per fixed point is thus
$O(n \cdot (nk + s({\mathcal T})) + n|X|)$, whose first term is lower
than that of our bound by the factor $k-1$, since the CbO tree offers up to $k-1$
candidates per attribute at every node. The degree skipping of
Corollary~\ref{cor:degskip} removes many of them, but not in the
worst case.
Therefore, the worst-case bounds do not explain the advantage of
GLinCbO, and we attribute it to the following effects, which these
bounds do not capture. The counter reuse avoids recounting the
inherited part, the early stop aborts most failing candidates after
inspecting a fraction of the theory, and the pruning of
Section~\ref{sec:pruning} avoids many failing candidates altogether.
The controlled ablation in Section~\ref{sec:results} shows that the
counter reuse is the decisive technique; the early stop alone also
accelerates the baseline.
For a non-linear $\lat$, the
degree buckets of Section~\ref{sec:glcnonlin} retain all the above
bounds. With the pair counters, $s({\mathcal T})$ is replaced by
$\hat{s}({\mathcal T}) \le (k-1)\, s({\mathcal T})$, and the chain
decomposition into $d$ chains adds an $O(d)$ factor to the processing
of every increase of $D(y)$.

\subsection{Non-linear scales}
\label{sec:nonlinear}
\label{sec:glcnonlin}
Belohlavek \& Vychodil assume a linearly ordered $\lat$ both in
GLinClosure and in the graded NextClosure \cite{BeVy:GLinClosure,BeVy:ADG2}.
Nothing in Sections~\ref{sec:events} and~\ref{sec:fcbo} requires
linearity: Lemma~\ref{lem:hatc}, Theorem~\ref{thm:fcbo}, and
Observation~\ref{obs:cantest} hold for an arbitrary finite lattice
$\lat$ (this is why the order $\evord$ is defined via the linear
extension $\preceq$ rather than via the order of $\Lc$ itself), and
neither does the theory of pseudo-intents with globalization
(\cite[Rem.~3(a), Thms.~4 and~6]{BeVy:ADG2} and
Proposition~\ref{prop:dgany}). Therefore, the correctness of the
approach, including Theorem~\ref{thm:lectic}, is not tied to linear
scales, and the sorted lists $\mathit{list}[y]$ are the only
component of the algorithm that requires the linearity of $\lat$.
The discipline the lists implement is the following. The set of FAIs with $L(y) \le D(y)$ must at all times be
a \emph{prefix} of $\mathit{list}[y]$, growing as $D(y)$ grows, so
that the marker passes every entry at most once. A fixed order of the
list with this property for all theories exists if{}f the scale is a
chain (for a particular theory, only the degrees occurring as $L(y)$
matter). Namely,
prefixes of a single list are pairwise comparable, while the families
$\{ L \Impl R \mid L(y) \le b \}$, which the marker has to realize as
$D(y)$ ranges over $\Lc$, are ordered as the down-sets of $\lat$. We
describe three modifications of GLinClosure which remove the limitation.

\paragraph{Pair counters}
We count the pairs of $\rep{L}$ instead of the attributes of
$\supp(L)$. That is, we let
$\mathit{count}[L \Impl R] = |\rep{L} \setminus \rep{D}|$, and we let
$\mathit{list}[e]$, for $e \in \E$, be the (unordered) list of FAIs
with $e \in \rep{L}$. The queue $Z$ of Algorithm~\ref{alg:glc}
processes every pair of $\rep{D}$ at most once, so no markers are
needed at all. Note that this is Algorithm~\ref{alg:glc} with pair
counters, not the ordinary LinClosure for the crisp implications
$\rep{L} \Impl \rep{R}$ over $\E$. A firing adds the pairs
$\rep{D \cup R} \setminus \rep{D}$, which, for a non-linear $\lat$,
include pairs $\tu{y, D(y) \vee R(y)}$ that belong neither to
$\rep{D}$ nor to $\rep{R}$. In terms of Remark~\ref{rem:background},
this is LinCbO over $\E$ for the relative basis, with the background
implications not stored but applied implicitly by $\rep{\cdot}$, i.e.\
without the strictness required of the learned implications.
The counter reuse of Section~\ref{sec:reuse}
and Proposition~\ref{prop:strictfree} carry over with $\supp(L)$
replaced by $\rep{L}$. The price is the size of the representation,
as $s({\mathcal T})$ is replaced by $\hat{s}({\mathcal T}) =
\sum_{L \Impl R \in {\mathcal T}} (|\rep{L}| + |\supp(R)|) \le (k-1)\,
s({\mathcal T})$. This variant is implemented as the engine
\emph{pairs} of Section~\ref{sec:experiments}.

\paragraph{Chain decomposition}
We partition $\Lc \setminus \{0\}$ into chains $C_1, \dots, C_d$. By
Dilworth's theorem, $d$ may be taken to be the width of $\lat$. We
replace $\mathit{list}[y]$ by $d$ sorted lists, the $j$-th one holding
the FAIs with $L(y) \in C_j$, each with its own marker. Within one
chain, $\{ b \in C_j \mid b \le D(y) \}$ is a down-set of the chain
$C_j$, therefore a prefix of the $j$-th list, and it only grows with
$D(y)$. Consequently, the prefix discipline is restored at the price
of probing $d$ markers whenever $D(y)$ increases. The attribute
counters, their reuse, and Proposition~\ref{prop:strictfree} are
untouched, since every FAI is registered in exactly one list per
attribute of its support and is counted down there at most once.

\medskip
\paragraph{Degree buckets}
A chain decomposition with $d = 1$ exists if{}f $\lat$ is linear and
recovers GLinClosure. The opposite extreme, the decomposition into
the $k-1$ singleton chains, needs neither sorting nor markers. The
lists become buckets indexed by the exact value of $L(y)$, i.e.\ the
bucket of a pair $\tu{y,a} \in \E$ holds the FAIs with $L(y) = a$.
When the queue $Z$ processes the pair $\tu{y,a}$, the counters of the
FAIs in its bucket are decremented. As every pair of $\rep{D}$ is
processed exactly once, the counter of $L \Impl R$ is decremented at
$y$ exactly when the pair $\tu{y,L(y)}$ is processed, i.e.\ once
$L(y) \le D(y)$. A run then costs $O(nk + s({\mathcal T}))$ time for
an \emph{arbitrary} finite lattice $\lat$: each of the at most $|\E|$
pairs probes one bucket, and each entry of each bucket is visited at
most once. This is our bound for the linear case
(Section~\ref{sec:complexity}), including its term $nk$, which
accounts for the enumeration of the processed pairs.
The attribute counters and their
reuse are retained (Section~\ref{sec:reuse} applies with markers
omitted), and so is Proposition~\ref{prop:strictfree}. Consequently,
with the precomputed tables of Section~\ref{sec:complexity}, a
non-linear scale causes no asymptotic overhead, and the degree
buckets are asymptotically at least as efficient as both the pair counters and any chain decomposition
with $d > 1$. The engine \emph{linear} of Section~\ref{sec:experiments}
uses the degree buckets.

\section{Pruning}
\label{sec:pruning}
A substantial part of the computation is spent on candidates that
fail the canonicity test. The LCM-like pruning of
\cite{JaKoKr:Pruning} avoids many of these computations by learning
from the failures. The technique is order-theoretic and transfers to
the universe of pairs without change. Its basis is the following
monotonicity: for $B \subseteq D$ in $\Lc^Y$ and theories
${\mathcal T} \subseteq {\mathcal S}$, we have
\begin{align}
\label{eq:mono}
c_{\mathcal T}(B) \subseteq c_{\mathcal S}(D),
\end{align}
since the single step of \eqref{eq:ct} is monotone in the argument
(see the proof of \eqref{eq:fixpoints} in \ref{app:dg}) and adding
implications only adds firings. No
linearity of $\lat$ is involved.

\begin{proposition}
\label{prop:prune}
Let the candidate formed at a node with the closed set $B$ and
theory ${\mathcal T}$ via a pair $g = \tu{z,b}$ fail the canonicity
test because a pair $e = \tu{w,d}$ with $e \evords g$ was added:
$d \le c_{\mathcal T}(B \cup \{{}^{b\!}/z\})(w)$ and
$d \not\le (B \cup \{{}^{b\!}/z\})(w)$. Let later, at a node with a
closed set $D \supseteq B$ and theory
${\mathcal S} \supseteq {\mathcal T}$, the same pair $g$ be
considered, and suppose $d \not\le (D \cup \{{}^{b\!}/z\})(w)$.
Then the candidate at $D$ via $g$ fails the canonicity test as
well.
\end{proposition}

\begin{proof}
By \eqref{eq:mono},
$d \le c_{\mathcal T}(B \cup \{{}^{b\!}/z\})(w) \le
c_{\mathcal S}(D \cup \{{}^{b\!}/z\})(w)$, while
$d \not\le D(w)$. Therefore, $e$ lies in the representative set of the
computed closure but not in $\rep{D}$, and $e \evords g$, so the
test \eqref{eq:cantest} fails.
\end{proof}

The proposition is used exactly as in Janostik, Konecny \& Krajca's
ordinary pruning \cite[Sec.~3]{JaKoKr:Pruning}. A failure of the early
stop at the pair $e$ (the value returned by Algorithm~\ref{alg:glc})
is recorded as the pruning rule ``$g$ adds $e$''. Before a closure via
$g$ is computed, the rules are consulted (the pre-canonicity test of
\cite[Alg.~5]{JaKoKr:Pruning}), and if a rule ``$g$ adds $e$'' exists
whose $e = \tu{w,d}$ satisfies $d \not\le (D \cup \{{}^{b\!}/z\})(w)$
for the current closed set $D$, as required by
Proposition~\ref{prop:prune}, the candidate is skipped without any
computation. (For $w \neq z$, this means $e \notin \rep{D}$.)
Note that the
nodes explored after the failure within the subtree of the recording
node carry supersets of $B$ and extensions of ${\mathcal T}$, so
Proposition~\ref{prop:prune} applies. On the backtrack from the
recording node, the rule is removed. The LCM pruning
\cite[Sec.~3.2]{JaKoKr:Pruning} additionally removes, on every
descent, the rules whose right-hand side is the added pair, which
allows omitting the check whether $e$ lies in the current closed set.
The LCM-inspired pruning \cite[Sec.~3.3]{JaKoKr:Pruning} keeps these
rules and performs the check. Our implementation uses the LCM-inspired
pruning.
On the real datasets of
Section~\ref{sec:experiments}, in the $21$ runs of \emph{linear+p}
on the clarified contexts taking at least $100$\,ms, the pruning skips $6$--$73$\,\% of the
candidates that remain after the degree skipping of
Corollary~\ref{cor:degskip} below, on average $42$\,\% (for
instance, $496\,157$ of the $1\,138\,159$ candidates on \texttt{wine}
with $k=5$ and quantile cutpoints).

The pruning rules are indexed by the pair, so a rule recorded for
$\tu{z,b}$ is never used for another degree of $z$. The monotonicity
\eqref{eq:mono} decides some of these candidates as well.

\begin{corollary}
\label{cor:degskip}
Let the candidate formed at a node with the closed set $B$ via a pair
$g = \tu{z,b}$ fail the canonicity test because a pair
$e = \tu{w,d}$ with $e \evords g$ was added. Let $g' = \tu{z,b'}$ with
$b \le b'$ be considered later at the same node, and suppose that
$e \evords g'$ and $d \not\le (B \cup \{{}^{b'\!}/z\})(w)$. Then the
candidate via $g'$ fails the canonicity test as well. In particular,
\begin{enumerate}
\item[(i)] if $w \neq z$, i.e.\ $w < z$, this holds for every
$b' \ge b$ with $b' \not\le B(z)$;
\item[(ii)] if $w = z$, i.e.\ the closure overshoots $b$ at the
attribute $z$ itself, and $B(z) \le b$ (which holds for every pair
explored by the loop of Section~\ref{sec:mainloop}), this holds for
every $b' \ge b$ with $d \not\le b'$ and $\tu{z,d} \evords
\tu{z,b'}$; for a linear $\lat$, these are the degrees $b'$ with
$b \le b' < d$.
\end{enumerate}
\end{corollary}

\begin{proof}
The theory at the later time extends the theory ${\mathcal T}$ used
for the failure, and
$B \cup \{{}^{b\!}/z\} \subseteq B \cup \{{}^{b'\!}/z\}$, so
by \eqref{eq:mono}, $e$ lies in the representative set of the closure
computed via $g'$. Since $d \not\le (B \cup \{{}^{b'\!}/z\})(w)$, in
particular $d \not\le B(w)$, we have $e \notin \rep{B}$, and
$e \evords g'$, so the test \eqref{eq:cantest} fails. In case (i),
$e \evords g'$ holds since $w < z$, and
$(B \cup \{{}^{b'\!}/z\})(w) = B(w)$, where $d \not\le B(w)$ since
$e$ was added via $g$. In case (ii),
$(B \cup \{{}^{b'\!}/z\})(z) = b'$ since $B(z) \le b \le b'$ by
assumption.
\end{proof}

Within one node, the pairs of an attribute are explored with degrees
increasing with respect to $\preceq$, so after a failure via
$\tu{z,b}$, the corollary applies to some of the subsequent pairs of
$z$. On a non-linear scale, a later degree $b'$ need not satisfy
$b \le b'$, which must therefore be checked. (L\'opez-Rodr\'{\i}guez
et al.\ \cite[Ex.~2]{LoOjMoBe:FCbO} show that an analogous skipping
of degrees in a fuzzy InClose loses concepts on a non-linear scale,
and they repair it by skipping an interval of degrees
\cite[Thm.~4]{LoOjMoBe:FCbO}.) Our implementation keeps,
in the current node, the last failure of each attribute
(Remark~\ref{rem:orderchoice}) and skips the candidates described by
Corollary~\ref{cor:degskip} without any computation (\emph{degree
skipping}); this applies to all CbO-based engines of
Section~\ref{sec:experiments}. On a linear scale, graded NextClosure
avoids such candidates implicitly: \cite[Alg.~2]{BeVy:ADG2} tries
only the next degree $A(y)^+$ at each attribute $y$ and accepts an
overshoot at $y$ (see Section~\ref{sec:impl}).

\section{Experimental evaluation}
\label{sec:experiments}

\subsection{Implementation and correctness checks}
\label{sec:impl}
A prototype implementation accompanies the paper.\footnote{Sources, all datasets, and the results of all runs are
available at
\url{https://phoenix.inf.upol.cz/~konecnja/fcalad/}.}
We developed the prototype with the assistance of Claude (Anthropic),
a generative AI tool. We reviewed the code and validated it by the
correctness checks described below.
It provides three interchangeable closure engines under a common CbO
shell, namely the na\"ive closure (\emph{na\"ive}, the baseline of
\cite{BeVy:GLinClosure}), the pair-counter LinClosure (\emph{pairs}),
which works for an arbitrary finite lattice of truth degrees, and the
LinClosure with attribute counters (\emph{linear}). The engine
\emph{linear} uses the degree buckets of Section~\ref{sec:glcnonlin}
instead of the sorted lists; on a chain, the buckets probed when
$D(y)$ grows from $b$ to $b'$ are those of the degrees $d$ with
$b < d \le b'$, i.e.\ exactly the entries the marker would pass, and
for a non-linear $\lat$ they are taken from the precomputed lists of
Section~\ref{sec:complexity}. Despite its name, the engine
\emph{linear} thus works for any finite lattice. The latter two reuse the counters along
the CbO tree, and both may be combined with the pruning of
Section~\ref{sec:pruning} (the LCM-inspired variant; shortly
\emph{linear+p} for the linear engine). For the ablation below, the
engine \emph{no-reuse} is the engine \emph{linear} without the counter
reuse and with no other change: the same closure loop, degree
buckets, early stop, and degree skipping (and the same pruning in the
variant \emph{no-reuse+p}). Instead of inheriting the counters, every
closure starts with the counters equal to the sizes of the premises
and the empty set, processes the pairs of the start set
$B \cup \{{}^{b\!}/z\}$ through the buckets, as the NextClosure
baseline does with its start set, and then continues as in
\emph{linear}. Both engines compute the same closures with the same
early stops, so their difference is the effect of the counter reuse
alone.
All CbO-based engines use the degree skipping of
Corollary~\ref{cor:degskip}; \emph{linear+p$\,-$skip} denotes
\emph{linear+p} without it. The improvements of Bazhanov \&
Obiedkov (end of Section~\ref{sec:reuse}) are not implemented in the
prototype.
All engines compute ${}^{\down\up}$ over bitsets of objects
(Supplementary Section~S1).
In addition, the prototype implements the graded NextClosure of
\cite[Alg.~2]{BeVy:ADG2} as the state-of-the-art baseline, in the
same code base and with the same data structures, so that the
comparison isolates the algorithmic techniques. As in
\cite[Alg.~2]{BeVy:ADG2}, the lectic successor of the current set $A$
is searched by trying, for the attributes $y$ with $A(y) < 1$ from
the least significant one, the single candidate
$c_{\mathcal T}(A_{<y} \cup \{{}^{A(y)^+\!}/y\})$, where $A_{<y}$
is the restriction of $A$ to the attributes preceding $y$ and
$A(y)^+$ is the successor of $A(y)$ in the chain, and by accepting
it if the attributes preceding $y$ have not grown; an overshoot at
$y$ itself is accepted. The baseline is
combined with the na\"ive closure (\emph{nc+na\"ive}), with a
from-scratch LinClosure (\emph{nc+lin}), which approximates the
setup of \cite{BeVy:GLinClosure} without its strictness bookkeeping, or with a from-scratch LinClosure
with an early stop (\emph{nc+lin+es}): the closure is abandoned as
soon as a more significant attribute grows, as in the NextClosure
with early stop used by Bazhanov \& Obiedkov \cite{BaOb}
(cf.\ \cite{JaKoKr:LinCbO}).
We do not time \textsf{fcaR}: it implements the graded NextClosure
with the identity in place of the hedge, i.e.\ it computes a different
basis. The parallel NextClosures of Kriegel \& Borchmann
\cite{KrBo:NextClosures} are not included either, since all our
measurements are single-threaded; their sequential counterpart, the
NextClosure with background knowledge on the scaled context,
enumerates the same sets as the graded NextClosure by
Proposition~\ref{prop:background}.
None of the baselines uses the cardinalities and the waitlist of
GLinClosure, so the timed \emph{nc+lin} performs no strictness test at
all; by the argument of Proposition~\ref{prop:strictfree}, they are
unnecessary in NextClosure as well (Supplementary Section~S1).

The implementation is cross-checked on $780$ small random contexts
over eleven structures of truth degrees, four of them non-linear: all
engines produce identical visit sequences and theories, which for the
NextClosure baselines is a non-trivial consequence of
Theorem~\ref{thm:lectic}, and every computed theory is checked
exhaustively against the definitions.
Moreover, for five further admissible orders of the pairs
(Remark~\ref{rem:orderchoice}), namely the level-major order, the
order by increasing support, and three random interleavings, seven
engine variants compute the same bases and visit the same number of
fixed points as with \eqref{eq:evord}. On the real datasets, the
numbers of intents agree with \textsf{fcaR} \cite{CoEnLoMo:fcaR} on
the scaled contexts, and the bases agree with an independent
implementation of the NextClosure with background knowledge
\cite{Gan:Background}. The details are given in Supplementary
Section~S2.

\subsection{Datasets and graded scaling}
\label{sec:datasets}
We use eleven datasets from the UCI Machine Learning
Repository~\cite{uci}, including those used in the evaluation of the
ordinary LinCbO \cite{JaKoKr:LinCbO} (\texttt{crx}, \texttt{magic},
\texttt{bike\_day}, \texttt{bike\_hour}, \texttt{kegg}), complemented
with smaller classics (\texttt{iris}, \texttt{wine}, \texttt{glass},
\texttt{ecoli}, \texttt{seeds}, \texttt{haberman}).
Instead of binarization, numerical attributes are scaled
\emph{ordinally into grades}: for $k-1$ cutpoints
$c_1 < \dots < c_{k-1}$, the degree of an attribute value $v$ is
$i/(k-1)$ in the $k$-element chain, where
$i = |\{j \mid v \ge c_j\}| \in \{0,\dots,k-1\}$. This is the graded
analogue of ordinal scaling, i.e.\ instead of $k-1$ binary attributes
``$v \ge c_i$'', a single graded attribute records how many of the
thresholds are passed. The
cutpoints are placed equidistantly on $[\min,\max]$ (\texttt{lin}) or
at quantiles (\texttt{qua}). Categorical attributes are expanded
nominally with the crisp degrees $0$ and $1$; rows with missing values
are dropped.

Each context is used in two variants: as is, and \emph{object
clarified}, i.e.\ with duplicate rows merged.

\begin{remark}
Object clarification changes neither the intents nor the basis:
with globalization, $B^{\down\up}$ is the meet of the object rows
above $B$ \eqref{eq:rowmeet}, which is invariant under
duplication of rows. It only reduces the cost of the computation of
${}^{\down\up}$, which is linear in $|X|$. The effect is substantial
for large data; for instance, \texttt{kegg} with $k=5$ reduces from
$64\,608$ to $4\,281$ objects.
\end{remark}

\subsection{Results}
\label{sec:results}
All experiments have been performed on a computer with the AMD Ryzen~9
7950X CPU (16 cores, 32 threads), 32\,GB RAM, and Windows~11, compiled with
Microsoft Visual C++ 19.51 (\texttt{/O2}).
Table~\ref{tab:real} compares the engines on the clarified contexts
with equidistant cutpoints ($k \in \{3,5,7\}$; the quantile variants
behave similarly; they are given in Supplementary Section~S5). The four smallest datasets (\texttt{iris},
\texttt{haberman}, \texttt{seeds}, \texttt{ecoli}), whose bases are
computed within $7$\,ms by all engines, are omitted.
The effect of object clarification is shown in Supplementary
Section~S4. Times are in milliseconds unless stated
otherwise; all engines were capped at $300$\,s (TO).

\begin{table}[t]
\caption{Computation of the Duquenne--Guigues basis on real datasets
(object-clarified contexts, equidistant cutpoints). Fixed points =
$|\Int(X,Y,I)| + |{\mathcal T}|$; times in ms (s where marked),
medians of three runs. The first two engines are the NextClosure
baselines, the others are CbO-based (Section~\ref{sec:impl}).
\label{tab:real}}
\begin{center}
\scriptsize
\setlength{\tabcolsep}{2pt}
\begin{tabular}{llrrrrrrrrrrrr}
\toprule
dataset & $k$ & $|X|$ & $|Y|$ & $|{\mathcal T}|$ & \shortstack[r]{fixed\\points} & nc+lin & \shortstack[r]{nc+lin\\+es} & na\"ive & pairs & \shortstack[r]{no-\\reuse} & linear & \shortstack[r]{linear\\+p} & \shortstack[r]{linear+p\\$-$skip} \\
\midrule
glass & 3 & 61 & 9 & 75 & 270 & 0.8 & 0.5 & 0.6 & 0.4 & 0.4 & 0.4 & 0.3 & 0.4 \\
glass & 5 & 106 & 9 & 199 & 1\,231 & 5.7 & 3.3 & 5.0 & 2.3 & 3.3 & 2.2 & 1.7 & 2.5 \\
glass & 7 & 137 & 9 & 344 & 3\,944 & 20 & 13 & 22 & 7.5 & 13 & 6.3 & 5.0 & 9.2 \\
\addlinespace
wine & 3 & 169 & 13 & 423 & 2\,921 & 24 & 14 & 34 & 6.9 & 14 & 6.4 & 4.5 & 4.8 \\
wine & 5 & 178 & 13 & 1\,892 & 50\,267 & 866 & 597 & 1470 & 164 & 670 & 130 & 86 & 112 \\
wine & 7 & 178 & 13 & 3\,872 & 378\,151 & 11.1\,s & 9106 & 19.5\,s & 1620 & 12.6\,s & 1079 & 736 & 1190 \\
\addlinespace
crx & 3 & 501 & 46 & 2\,269 & 11\,836 & 2369 & 295 & 10.5\,s & 93 & 430 & 81 & 36 & 37 \\
crx & 5 & 569 & 46 & 3\,483 & 20\,385 & 6550 & 733 & 26.1\,s & 269 & 1148 & 148 & 79 & 91 \\
crx & 7 & 614 & 46 & 5\,162 & 34\,733 & 16.0\,s & 1816 & 59.6\,s & 655 & 2798 & 312 & 157 & 206 \\
\addlinespace
bike\_day & 3 & 665 & 39 & 2\,991 & 24\,955 & 1712 & 519 & 6825 & 143 & 696 & 112 & 74 & 78 \\
bike\_day & 5 & 717 & 39 & 5\,446 & 69\,299 & 6861 & 2457 & 28.0\,s & 668 & 3096 & 432 & 305 & 399 \\
bike\_day & 7 & 723 & 39 & 8\,105 & 162\,271 & 15.5\,s & 8566 & 72.3\,s & 2126 & 13.0\,s & 1059 & 791 & 1371 \\
\addlinespace
bike\_hour & 3 & 6\,961 & 41 & 11\,041 & 185\,386 & 59.1\,s & 17.1\,s & 192.2\,s & 2420 & 23.1\,s & 2020 & 1290 & 1330 \\
bike\_hour & 5 & 11\,667 & 41 & 35\,529 & 913\,447 & TO & 258.1\,s & TO & 47.2\,s & TO & 32.1\,s & 22.2\,s & 24.2\,s \\
bike\_hour & 7 & 14\,032 & 41 & 72\,655 & 2\,850\,633 & TO & TO & TO & TO & TO & 180.0\,s & 140.3\,s & 203.2\,s \\
\addlinespace
magic & 3 & 712 & 10 & 209 & 2\,940 & 5.1 & 4.1 & 4.4 & 2.8 & 3.8 & 2.6 & 2.5 & 2.5 \\
magic & 5 & 2\,680 & 10 & 1\,364 & 43\,744 & 215 & 181 & 276 & 92 & 208 & 67 & 60 & 65 \\
magic & 7 & 5\,755 & 10 & 4\,926 & 380\,365 & 5853 & 5084 & 7260 & 2210 & 6365 & 1225 & 1104 & 1218 \\
\addlinespace
kegg & 3 & 928 & 28 & 549 & 2\,744 & 98 & 27 & 231 & 12 & 26 & 10 & 5.7 & 6.0 \\
kegg & 5 & 4\,281 & 28 & 3\,428 & 54\,551 & 8093 & 2029 & 22.1\,s & 370 & 2346 & 307 & 171 & 220 \\
kegg & 7 & 8\,999 & 28 & 12\,436 & 568\,769 & 270.1\,s & 95.1\,s & TO & 10.5\,s & 129.7\,s & 7530 & 3804 & 5925 \\
\bottomrule
\end{tabular}

\end{center}
\end{table}

Each configuration was run three times, single-threaded, with up to
four runs executed in parallel on the $16$ physical cores; the
reported time is the median of the three runs. After a run exceeding
the cap, the configuration was not repeated further, and it is
reported as TO unless the majority of its runs finished (a timeout
counting as an infinite time in the median). The times are wall-clock
times of the computation of the basis, excluding the input and the
scaling. The run-to-run spread (the ratio of the slowest to the
fastest of the three runs, minus one) has a median of $3$\,\% and
reaches $51$\,\%, so that differences of a few percent are within the
noise. The results of all $132$ configurations and all engines, including
those not shown in the tables, are included with the sources. The
statistics of the ratios reported below are taken over the
$66$ clarified configurations with $k \in \{3,5,7\}$ ($11$ datasets,
both cutpoint placements). The unclarified variants are omitted
there: they visit the same sets and compute the same closures, and
they differ only in the cost of ${}^{\down\up}$, so they are not
independent measurements. The statistics are restricted to the runs
in which both compared engines finished and the slower one took at
least $100$\,ms; the number of such runs is given in parentheses.

\paragraph{Ablation}
The engines of Table~\ref{tab:real} add the techniques
successively, so that their contributions can be read off from the
table. Each step changes one technique, except for the step from the
NextClosure baseline to the CbO traversal, which changes the
enumeration, the start set of the closure, and the degree skipping
together (see below); the effect of the counter reuse is isolated
exactly.
On the common set of the $23$ runs in which all of \emph{nc+lin},
\emph{nc+lin+es}, \emph{no-reuse}, \emph{linear}, and \emph{linear+p}
finished, the median factors of the successive steps are $1.8\times$
(early stop in the baseline), $0.74\times$ (CbO traversal without the
counter reuse, i.e.\ a slowdown), $7.6\times$ (counter reuse), and
$1.5\times$ (pruning), and the median factor of \emph{linear+p} over
\emph{nc+lin+es} on these runs is $9.3\times$. The individual steps
are discussed below; the statistics there are taken over all runs in
which the two compared engines finished.
\begin{itemize}
\item \emph{Early stop in the baseline.} The early stop alone
accelerates the graded NextClosure: \emph{nc+lin+es} improves on
\emph{nc+lin} by a median factor of $1.8\times$ ($23$ runs), up to
$9\times$ on \texttt{crx} with $k=5$ ($6.6$\,s vs.\ $0.73$\,s in
Table~\ref{tab:real}).
\item \emph{Enumeration over the pairs without the counter reuse.}
Replacing the attribute-wise successor search of the baseline by the
CbO traversal over the pairs (Section~\ref{sec:complexity}) while
computing every closure without inherited counters does not pay off:
\emph{no-reuse} is slower than \emph{nc+lin+es} by a median factor of
$1.35\times$ ($23$ runs; the quartiles are $1.20\times$ and
$1.45\times$), although it computes almost the same number of
closures (at most $41$\,\% more, the median being $4$\,\%). Its start
set $B \cup \{{}^{b\!}/z\}$ contains all pairs of $B$, whereas the
start set $A_{<y} \cup \{{}^{A(y)^+\!}/y\}$ of the baseline contains
only the pairs preceding $y$, so that \emph{no-reuse} processes more
pairs before the early stop can take effect.
\item \emph{Counter reuse.} The reuse of the counters along the CbO
tree (Section~\ref{sec:reuse}) is the decisive technique. Since
\emph{linear} and \emph{no-reuse} compute the same closures (the
numbers of closures agree in all runs) and differ only in the
initialization of the counters, their ratio isolates its effect:
\emph{linear} improves on \emph{no-reuse} by a median factor of
$7.6\times$ ($23$ runs; the quartiles are $5.9\times$ and
$11.5\times$), between $3.1\times$ on \texttt{magic} and $22\times$
on \texttt{crx} with $k=5$ and quantile cutpoints. In five further
runs, \emph{no-reuse} exceeded its cap while \emph{linear} finished.
With the pruning, \emph{linear+p} improves on \emph{no-reuse+p} by a
median factor of $7.0\times$ ($26$ runs; the quartiles are
$4.7\times$ and $9.8\times$). The reuse thus turns the CbO traversal,
which alone is slower than the baseline, into the faster method: the
joint effect of the traversal and the reuse, \emph{nc+lin+es} against
\emph{linear}, is a median factor of $6.6\times$ ($25$ runs; the
quartiles are $4.6\times$ and $8.3\times$), up to $13\times$ on
\texttt{kegg} with $k=7$.
\item \emph{Pruning and degree skipping.} The pruning of
Section~\ref{sec:pruning} improves \emph{linear} by a median factor
of $1.5\times$ ($24$ runs), up to $2.0\times$ on \texttt{crx} with
$k=7$. The degree skipping (Corollary~\ref{cor:degskip}) skips
$10$--$79$\,\% of the candidates of \emph{linear} (on average
$48$\,\%) in the runs taking at least $100$\,ms, but many of them
would otherwise be pruned, so that its effect on \emph{linear+p} is a
median factor of $1.3\times$ ($22$ runs), up to $1.8\times$ on
\texttt{bike\_day} with $k=7$ and quantile cutpoints.
\item \emph{Pair counters.} The attribute counters of \emph{linear}
improve on the pair counters of \emph{pairs} by a median factor of
$1.5\times$ ($24$ runs), up to $2.7\times$.
\end{itemize}

\paragraph{Our observations}
\begin{itemize}
\item Compared with the strongest baseline, \emph{nc+lin+es}, the
full stack, \emph{linear+p}, is faster by a median factor of
$9.8\times$ ($25$ runs; the quartiles are $7.0\times$ and $12.4\times$),
up to $25\times$ on \texttt{kegg} with $k=7$ ($95.1$\,s vs.\ $3.8$\,s),
and at least $3.0\times$ (on \texttt{magic}). In three further runs,
\emph{nc+lin+es} exceeded its cap while \emph{linear+p} finished, so
only lower bounds are known. They are $12\times$ on \texttt{kegg} with
$k=3$ and $14\times$ on \texttt{wine} with $k=7$, both with quantile
cutpoints, where \emph{linear+p} took $25$\,s and $21$\,s; on
\texttt{bike\_hour} with $k=7$, the bound of $2.1\times$ merely
reflects the cap. Against \emph{nc+lin}, the factor is $18\times$
($23$ runs), up to $102\times$.
\item The factor of \emph{linear+p} over \emph{nc+lin+es} depends on
the dataset. Its median over the variants of a dataset is $15$--$18\times$ on \texttt{crx} and \texttt{kegg},
$9$--$12\times$ on \texttt{bike\_day}, \texttt{bike\_hour}, and
\texttt{wine}, $7.5\times$ on \texttt{glass}, and $4.6\times$ on
\texttt{magic}.
\item The LinClosure-based engines are faster than the na\"ive
closure except on the smallest bases: \emph{linear} improves on
\emph{na\"ive} by a median factor of $61\times$ ($21$ runs), up to
$191\times$ on \texttt{crx} with $k=7$ ($59.6$\,s vs.\ $0.31$\,s).
\item The engines \emph{nc+na\"ive} and \emph{na\"ive} compute the
same closures under different (yet both lectic) enumerations, the
CbO one computing slightly more candidates (at most $13$\,\% more,
the median being $1$\,\%). Their runtimes are comparable (median
ratio $1.0\times$, between $0.90\times$ and $1.07\times$). Therefore,
the speedup comes from the closure algorithm and the CbO-level reuse,
not from the enumeration scheme.
\end{itemize}

\paragraph{Comparison with the ordinary LinCbO}
The ordinary LinCbO computes the graded basis on the scaled context
$\tu{X,\E,I^\times}$ if the background implications \eqref{eq:background}
are put into its theory before the run
(Proposition~\ref{prop:background}), as in the NextClosure with background knowledge
\cite{Gan:Background}. We added them to the publicly available
implementation of LinCbO with the LCM pruning (on the page referenced
above); since our scales are chains, it suffices to insert
$\{\tu{y,a}\} \Impl \{\tu{y,a'}\}$ for every degree $a$ with a
non-zero predecessor $a'$. The program was compiled by the same
compiler and run with the same methodology as our engines, and it
computes bases of the same sizes on all $122$ configurations on which
it finished (Table~\ref{tab:crisp}). This second route already improves
upon the state of the art: it is faster than \emph{nc+lin+es} by a
median factor of $4.9\times$ ($25$ runs). The engine \emph{linear+p}
is faster than it by a median factor of $2.0\times$ ($23$ runs; the
quartiles are $1.7\times$ and $2.9\times$), up to $6.3\times$ on
\texttt{crx} with $k=7$; the ordinary LinCbO took $17$\,\% less time
on \texttt{bike\_hour} with $k=3$. Both programs exceeded the cap on
the same configurations. (Without the background implications,
LinCbO computes the ordinary Duquenne--Guigues basis of
$\tu{X,\E,I^\times}$, which on our data is only slightly larger than
the graded basis, by $3$\,\% in the median, at most $4.5\times$.)

To exclude the differences between the two implementations, we also
ran our own engines on the scaled contexts with the background
implications in the theory, i.e.\ the same code with
$\lat = \mathbf{2}$ (column ``linear+p scaled+bg''). This program is
about as fast as the public LinCbO with the background implications
(median ratio $1.13\times$; the quartiles are $0.96\times$ and
$1.29\times$). It visits the same sets and computes the same bases as
the graded runs, and the graded representation is faster by a median
factor of $2.2\times$ for \emph{linear+p} ($23$ runs; the quartiles
are $1.6\times$ and $2.9\times$), at least $1.2\times$ in each run.
The gain grows with the number of degrees: the medians are
$1.3\times$, $2.1\times$, and $3.0\times$ for $k = 3$, $5$, and $7$.
It comes from the treatment of the degrees of one attribute. In the
scaled context, the order of the degrees is expressed by explicit
background implications, which are processed in every closure; in
the graded representation, it is built into the attribute counters
and the degree buckets, and the degree skipping
(Corollary~\ref{cor:degskip}) has no counterpart in the scaled
context. The background implications may also be applied implicitly
in a crisp implementation; our engine \emph{pairs} is essentially such
an implementation (Remark~\ref{rem:background}), and the attribute
counters improve on it by the smaller factor of $1.5\times$
(Ablation above).

\begin{table}[t]
\caption{The graded basis computed via the scaled crisp context
$\tu{X,\E,I^\times}$ (object-clarified contexts, equidistant
cutpoints; times in ms, s where marked, medians of three runs).
$|$DG$|$ is the size of the ordinary Duquenne--Guigues basis of
$\tu{X,\E,I^\times}$, computed by LinCbO without the background
implications; LinCbO+bg computes the graded basis
($|{\mathcal T}|$ FAIs). The last two columns are our engine
\emph{linear+p} on the scaled context with the background
implications and on the graded context.\label{tab:crisp}}
\begin{center}
\scriptsize
\setlength{\tabcolsep}{3pt}
\begin{tabular}{llrrrrr}
\toprule
dataset & $k$ & $|{\mathcal T}|$ & \shortstack[r]{$|$DG$|$ of\\$\tu{X,\E,I^\times}$} & \shortstack[r]{LinCbO\\+bg} & \shortstack[r]{linear+p\\scaled+bg} & \shortstack[r]{linear\\+p} \\
\midrule
glass & 3 & 75 & 79 & 0.3 & 0.4 & 0.3 \\
glass & 5 & 199 & 210 & 3.4 & 2.6 & 1.7 \\
glass & 7 & 344 & 366 & 16 & 11 & 5.0 \\
\addlinespace
wine & 3 & 423 & 427 & 5.2 & 4.7 & 4.5 \\
wine & 5 & 1\,892 & 1\,898 & 164 & 136 & 86 \\
wine & 7 & 3\,872 & 3\,890 & 2170 & 1956 & 736 \\
\addlinespace
crx & 3 & 2\,269 & 2\,311 & 46 & 45 & 36 \\
crx & 5 & 3\,483 & 3\,612 & 236 & 164 & 79 \\
crx & 7 & 5\,162 & 5\,380 & 987 & 474 & 157 \\
\addlinespace
bike\_day & 3 & 2\,991 & 3\,025 & 76 & 91 & 74 \\
bike\_day & 5 & 5\,446 & 5\,547 & 499 & 642 & 305 \\
bike\_day & 7 & 8\,105 & 8\,273 & 2188 & 2851 & 791 \\
\addlinespace
bike\_hour & 3 & 11\,041 & 11\,078 & 1067 & 1622 & 1290 \\
bike\_hour & 5 & 35\,529 & 35\,638 & 33.0\,s & 48.7\,s & 22.2\,s \\
bike\_hour & 7 & 72\,655 & 72\,837 & 286.3\,s & TO & 140.3\,s \\
\addlinespace
magic & 3 & 209 & 215 & 2.9 & 2.7 & 2.5 \\
magic & 5 & 1\,364 & 1\,377 & 98 & 96 & 60 \\
magic & 7 & 4\,926 & 4\,946 & 1997 & 2678 & 1104 \\
\addlinespace
kegg & 3 & 549 & 555 & 6.1 & 6.2 & 5.7 \\
kegg & 5 & 3\,428 & 3\,451 & 290 & 289 & 171 \\
kegg & 7 & 12\,436 & 12\,477 & 10.1\,s & 9868 & 3804 \\
\bottomrule
\end{tabular}

\end{center}
\end{table}

\paragraph{Order of the pairs}
All runs above use the attribute-major order \eqref{eq:evord}. Every
admissible order gives the same basis (Remark~\ref{rem:orderchoice}),
and the order of attributes is known to affect the cost of CbO-type
algorithms on ordinary \cite{AdHi:Ordering} and fuzzy
\cite{LoOj:Rearrangement} contexts. We therefore measured its effect
on $18$ clarified configurations of ten of the eleven datasets (all
except \texttt{haberman}), with $k$ from $3$ to $7$. For \emph{linear+p}, we used the level-major order, the
order by increasing support $|\{x \mid a \le I(x,y)\}|$ of the pairs,
and three random interleavings of the attributes. For the ordinary
LinCbO with the background implications, an arbitrary order of the
columns of $\tu{X,\E,I^\times}$ is allowed.
We used ten orders: the attribute-major, the level-major, and the
increasing-support order as above, the attribute-major order with
increasing degrees, the level-major order with the lowest degrees
first, the order by decreasing support, the attributes sorted by their
graded sums with decreasing degrees, and three random permutations of
all columns. These runs are separate from those of
Table~\ref{tab:crisp}; counters were added to the ordinary LinCbO. All times are
medians of three runs; the statistics below are taken over the $13$
configurations in which the slower program took at least $100$\,ms.

GLinCbO is much less sensitive to the order than the ordinary LinCbO. The order by increasing support
takes $0.86$ of the time of the attribute-major order in the median
(between $0.74$ and $0.96$), the level-major order $0.95$ (between
$0.85$ and $1.16$), and the random interleavings $0.94$ (between
$0.75$ and $1.25$). For the ordinary LinCbO, the level-major order with the
highest degrees first takes $0.76$ of the time of the attribute-major
order in the median (between $0.51$ and $1.04$), the best of the ten
orders, chosen a posteriori for every configuration, $0.70$ (between
$0.51$ and $1.00$), while the order by increasing support ranges from
$0.55$ to $1.42$. In the scaled context, the level-major order with
the highest degrees first reduces the number of failed canonicity
tests compared with the attribute-major order, by at least one half
in $11$ of the $18$ configurations. The level-major order with the
lowest degrees first reduces the work of the counters instead, but
multiplies the failures. In the
graded representation, the degrees of one attribute are processed
together by the degree buckets, and the attribute-major order already
puts the higher degrees first.

Consequently, the advantage of the graded representation is smaller
when both programs use a good order. On these configurations,
\emph{linear+p} is faster than the ordinary LinCbO with the background
implications by a median factor of $2.1\times$ with the
attribute-major order in both programs. With the order by increasing
support for \emph{linear+p} and the level-major order for LinCbO, the
factor is $1.9\times$ (between $1.2\times$ and $3.4\times$).
Against the best of the ten orders for LinCbO, chosen with hindsight,
it is $1.7\times$ (between $1.2\times$ and $3.4\times$) with the order
by increasing support for \emph{linear+p}, and $1.5\times$ (between
$1.1\times$ and $2.7\times$) with its attribute-major order. The
smallest factors occur on \texttt{bike\_hour} with $k=3$, on which the
ordinary LinCbO was faster in Table~\ref{tab:crisp}; on this
configuration, the two programs are within the variation between
separate measurements.

\paragraph{Non-linear scales}
All our real datasets are scaled ordinally into chains. To evaluate
the non-linear case and the effect of the length of the scale, we
generated random contexts over the lattices of
Table~\ref{tab:height}: \L{}ukasiewicz chains with $3$ to $17$
degrees, the Boolean algebras $\mathbf{2}^2$ and $\mathbf{2}^3$, the
four-element Boolean algebra with an extra top
$\mathbf{2}^2 \oplus \mathbf{1}$ (a Heyting algebra), and the products
\L{}$_3 \times$\L{}$_2$, \L{}$_4 \times$\L{}$_2$, and
\L{}$_3 \times$\L{}$_3$ of \L{}ukasiewicz chains. For every lattice,
five contexts with $|X| = 400$ objects, $|Y| = 8$ attributes, and
$50$\,\% zero entries are generated, the non-zero degrees being
uniformly random. Every engine was run three times on every context.
Besides our engines, the table includes the second route of
Proposition~\ref{prop:background}: the engine \emph{linear+p} on the
scaled binary context with a minimal set of the background
implications \eqref{eq:background}, namely
$\{\tu{y,a}\} \Impl \{\tu{y,b}\}$ for $0 < b$ covered by $a$ and the
join implications for incomparable $a$ and $b$ (column
``scaled+bg''). All engines visit the same fixed points and compute
the same bases on all $70$ contexts, in all runs.

\begin{table}[t]
\caption{Random contexts over chains and non-linear lattices, sorted by
the height h of $\lat$ ($|X| = 400$, $|Y| = 8$, $50$\,\% zero
entries, five contexts per lattice; w is the width of $\lat$).
$|{\mathcal T}|$, fixed points, and the time of \emph{linear+p} in ms
are medians over the contexts, the time on a context being the median
of three runs; the ratios of times are medians of the per-context
ratios. The column scaled+bg is \emph{linear+p} on the scaled binary
context with the background implications.\label{tab:height}}
\begin{center}
\scriptsize
\setlength{\tabcolsep}{3pt}
\begin{tabular}{lrrrrrrrrrr}
\toprule
$\lat$ & $|L|$ & h & w & $|{\mathcal T}|$ & \shortstack[r]{fixed\\points} & \shortstack[r]{linear\\+p} & $\frac{\text{na\"ive}}{\text{linear}}$ & $\frac{\text{no-reuse}}{\text{linear}}$ & $\frac{\text{pairs+p}}{\text{linear+p}}$ & $\frac{\text{scaled+bg}}{\text{linear+p}}$ \\
\midrule
\L{}$_{3}$ & 3 & 2 & 1 & 301 & 2\,584 & 1.8 & 2.1 & 1.9 & 1.11 & 1.28 \\
$\mathbf{2}^2$ & 4 & 2 & 2 & 1\,196 & 5\,307 & 7.1 & 7.3 & 3.2 & 1.13 & 1.36 \\
\addlinespace
\L{}$_{4}$ & 4 & 3 & 1 & 871 & 7\,070 & 7.3 & 4.3 & 2.9 & 1.22 & 1.69 \\
$\mathbf{2}^2 \oplus \mathbf{1}$ & 5 & 3 & 2 & 2\,079 & 11\,277 & 31 & 9.3 & 4.6 & 1.25 & 1.76 \\
\L{}$_3 \times$\L{}$_2$ & 6 & 3 & 2 & 3\,245 & 13\,536 & 52 & 14.3 & 5.0 & 1.26 & 2.07 \\
$\mathbf{2}^3$ & 8 & 3 & 3 & 6\,807 & 21\,851 & 141 & 22.6 & 7.9 & 1.24 & 1.87 \\
\addlinespace
\L{}$_{5}$ & 5 & 4 & 1 & 1\,613 & 14\,089 & 21 & 6.4 & 3.8 & 1.42 & 2.28 \\
\L{}$_4 \times$\L{}$_2$ & 8 & 4 & 2 & 5\,322 & 28\,254 & 116 & 20.3 & 6.1 & 1.60 & 2.98 \\
\L{}$_3 \times$\L{}$_3$ & 9 & 4 & 3 & 6\,256 & 28\,406 & 189 & 14.6 & 6.3 & 1.47 & 2.82 \\
\addlinespace
\L{}$_{6}$ & 6 & 5 & 1 & 2\,190 & 21\,074 & 34 & 7.5 & 4.2 & 1.55 & 3.08 \\
\addlinespace
\L{}$_{8}$ & 8 & 7 & 1 & 3\,392 & 44\,114 & 163 & 7.8 & 5.7 & 1.77 & 3.60 \\
\addlinespace
\L{}$_{9}$ & 9 & 8 & 1 & 3\,632 & 45\,200 & 145 & 7.7 & 4.7 & 2.05 & 4.86 \\
\addlinespace
\L{}$_{13}$ & 13 & 12 & 1 & 4\,854 & 85\,501 & 437 & 9.9 & 5.0 & 2.43 & 7.17 \\
\addlinespace
\L{}$_{17}$ & 17 & 16 & 1 & 6\,087 & 134\,971 & 818 & 8.6 & 6.1 & 2.73 & 8.42 \\
\bottomrule
\end{tabular}

\end{center}
\end{table}

The engines behave on the non-linear lattices as on the chains,
in accordance with Section~\ref{sec:glcnonlin}: the counter reuse is
the decisive technique (\emph{linear} improves on \emph{no-reuse} by a
median factor of $5.0\times$ on the non-linear lattices and
$4.2\times$ on the chains), and the na\"ive closure is slower by a
median factor of $14\times$ and $7.0\times$, respectively. The
graded representation is faster than the scaled context with the
background implications on all $70$ contexts, and its advantage grows
with the height of the lattice rather than with its size or width: the
median ratio is $1.3$--$1.4\times$ for height $2$, $1.7$--$2.1\times$
for height $3$, $2.3$--$3.0\times$ for height $4$, and $3.1$, $3.6$,
$4.9$, $7.2$, and $8.4\times$ for the chains of heights $5$, $7$, $8$,
$12$, and $16$. In the scaled context, a chain of degrees of length
$h$ is expressed by a chain of explicit background implications,
which take part in every closure; the graded representation replaces
them by the degree buckets. The comparison with the pair counters,
which apply the order of the degrees implicitly
(Remark~\ref{rem:background}), shows the same tendency at a smaller
scale: \emph{linear+p} improves on \emph{pairs+p} by $1.1\times$ for
height $2$ and by $2.7\times$ for the chain with $17$ degrees. The
evaluation on real data with non-linear scales remains open.

\section{Conclusions and further research}
\label{sec:conclusions}
We adapted LinCbO to graded attributes via the cutlike representation
of graded attribute sets \cite{Bel:FRS} and the reduction of fuzzy
closure operators to ordinary ones \cite{BeKo:Reduction}.
We believe that the main insight is that correctness and efficiency
are two separate questions. The correctness of CbO-style enumeration
is a purely order-theoretic matter that transfers via the cutlike
representation for an arbitrary finite lattice of truth degrees. The
linearity of the scale is exploited only by the sorted lists of the
closure data structures, and the degree buckets, which do without it,
retain the complexity bound of the linear case
(Section~\ref{sec:glcnonlin}).

The experiments separate the effects. The counter reuse is the
decisive technique (a median factor of $7.6$ in the controlled
ablation), and the graded representation itself pays off: the same
code computing the same basis on the scaled binary context with the
background implications is slower by a median factor of $2.2$, and
increasingly so with the number of degrees and, on random contexts,
with the height of the lattice.
The advantage remains when the ordinary LinCbO is given the best of
ten orders of the columns (a median factor of $1.5$ to $1.7$ on $13$
configurations, depending on the order used by GLinCbO), whereas
GLinCbO is much less sensitive to the order of the pairs.
These advantages are empirical: the worst-case bound per fixed point
of the CbO-based algorithm exceeds that of the graded NextClosure by
the factor $k-1$ (Section~\ref{sec:complexity}), since the CbO tree
offers more candidates, many of which the degree skipping and the
pruning remove in practice.

We expect the approach to cover also the isotone concept-forming operators
\cite{GePo:NDFC,Pop:GAFC,BaBeKoVy:IsoHedges,Ko:Isotone} with a hedge
on the object side and the identity on the attribute side. Their
attribute-side compound operator is an interior operator on $\Lc^Y$,
i.e.\ a closure operator over the dual scale, and with globalization
only the order of the scale matters (Remark~\ref{rem:orderonly}).
Hence we expect that it suffices to dualize the degrees of the data,
compute the basis, and read the degrees of the resulting implications
dually; we have not worked out the details. In
FCA of data with positive and negative graded attributes
\cite{BaKo:LCAPN,Ko:AIPN}, the two orders mix within one universe;
the cutlike representation handles this by splitting every attribute
into a positive and a negative part, the latter with dually ordered
degrees. What has to be established there is the theory, namely the
validity and models of the implications and the existence,
uniqueness, and minimality of the system of pseudo-intents, rather
than the algorithm.

In our future research, we want to explore:
\begin{itemize}
\item the integration into the publicly available implementation of
the ordinary LinCbO built on the framework of Bazhanov \& Obiedkov
\cite{BaOb};
\item the evaluation on real data with non-linear scales;
\item the theory of the bases for data with positive and negative
graded attributes.
\end{itemize}

\appendix
\section{The graded basis for a non-linear scale}
\label{app:dg}
We prove Proposition~\ref{prop:dgany} and \eqref{eq:fixpoints} for an
arbitrary finite $\lat$ with globalization. Recall that a theory
${\mathcal T}'$ is complete in $\tu{X,Y,I}$ if{}f
$\Mod({\mathcal T}') = \Int(X,Y,I)$, and that by
\eqref{eq:crispvalid}, an FAI $A \Impl B$ is valid in $M$ if{}f
$A \subseteq M$ implies $B \subseteq M$.

\begin{proof}[Proof of Proposition~\ref{prop:dgany}]
Existence and uniqueness: the condition \eqref{eq:psint} for $P$
refers only to the pseudo-intents strictly contained in $P$, so
$\mathcal{P}$ is determined uniquely by induction along any linear
extension of $\subset$ on the finite set $\Lc^Y$.

Completeness: every intent $M$ is a model of \eqref{eq:dgbasis},
since $P \subseteq M$ implies $P^{\down\up} \subseteq M^{\down\up}
= M$. Conversely, let $M$ be a model with $M \neq M^{\down\up}$. Then
$Q^{\down\up} \subseteq M$ for every $Q \in \mathcal{P}$ with
$Q \subset M$, i.e.\ $M \in \mathcal{P}$ by \eqref{eq:psint}, and the
FAI $M \Impl M^{\down\up}$ is not valid in $M$, a contradiction.

Minimality: let ${\mathcal T}'$ be complete. Every $P \in
\mathcal{P}$ is not an intent, hence not a model of ${\mathcal T}'$,
so we may choose $A_P \Impl B_P \in {\mathcal T}'$ with
$A_P \subseteq P$ and $B_P \not\subseteq P$. The FAI is valid in the
intent $A_P^{\down\up}$, so $B_P \subseteq A_P^{\down\up}$. We show
that $P \mapsto A_P \Impl B_P$ is injective. Suppose that
$A_{P_1} \Impl B_{P_1} = A_{P_2} \Impl B_{P_2} = A \Impl B$ for
$P_1 \neq P_2$. If $P_1 \subset P_2$, then
$B \subseteq A^{\down\up} \subseteq P_1^{\down\up} \subseteq P_2$ by
\eqref{eq:psint}, contrary to $B \not\subseteq P_2$; symmetrically
for $P_2 \subset P_1$. Hence $M = P_1 \cap P_2$ is strictly contained
in both. As $A \subseteq M$ and $B \not\subseteq M$, $M$ is not a
model of ${\mathcal T}'$, hence not an intent, hence, by the
completeness shown above, not a model of \eqref{eq:dgbasis}. So there
is $Q \in \mathcal{P}$ with $Q \subseteq M$ and
$Q^{\down\up} \not\subseteq M$. But $Q \subset P_1$ and
$Q \subset P_2$ give $Q^{\down\up} \subseteq P_1 \cap P_2 = M$ by
\eqref{eq:psint}, a contradiction.
\end{proof}

\begin{proof}[Proof of \eqref{eq:fixpoints}]
The single step
$Z \mapsto Z^{\mathcal T}$ is monotone despite the strict condition
(if $L \subset Z_1 \subseteq Z_2$, then $L = Z_2$ is impossible), so
$c_{\mathcal T}$ is a closure operator on the finite lattice
$\Lc^Y$, and $c_{\mathcal T}(Z) = Z$ if{}f $Z^{\mathcal T} = Z$. For
\eqref{eq:fixpoints}, an intent $Z$ satisfies $Z^{\mathcal T} = Z$,
as $P \subset Z$ implies $P^{\down\up} \subseteq Z^{\down\up} = Z$,
and so does a pseudo-intent $Z$ by \eqref{eq:psint}. Conversely, if
$Z^{\mathcal T} = Z$ and $Z$ is not an intent, then
$Q^{\down\up} \subseteq Z$ for every $Q \in \mathcal{P}$ with
$Q \subset Z$, so $Z \in \mathcal{P}$ by \eqref{eq:psint}.
\end{proof}

\section*{CRediT authorship contribution statement}
\textbf{Jan Konecny}: Conceptualization, Methodology, Software,
Validation, Formal analysis, Investigation, Data curation,
Visualization, Writing -- original draft, Writing -- review \&
editing.

\section*{Declaration of competing interest}
The author declares that he has no known competing financial
interests or personal relationships that could have appeared to
influence the work reported in this paper.

\section*{Funding}
This research did not receive any specific grant from funding agencies
in the public, commercial, or not-for-profit sectors.

\section*{Data availability}
The implementation and all datasets used in the experimental
evaluation, including the tool for the graded scaling of the raw
data, are publicly available at
\url{https://phoenix.inf.upol.cz/~konecnja/fcalad/}.

\section*{Declaration of generative AI and AI-assisted technologies in
the manuscript preparation process}
During the preparation of this work the author used Claude (Anthropic)
to improve the language and the organization of the text and to check
the text for errors. The use of Claude in the development of the
prototype implementation is described in Section~\ref{sec:impl}.
After using this tool, the author reviewed and edited the content as needed and takes
full responsibility for the content of the published article.


\begin{thebibliography}{10}

\bibitem{AdHi:Ordering}
Fernand Adam and Tobias Hille.
\newblock Revisiting attribute ordering for concept mining.
\newblock In {\em Conceptual Knowledge Structures (CONCEPTS 2026)}, volume
  16811 of {\em Lecture Notes in Computer Science}, pages 168--175. Springer,
  2027.

\bibitem{BaBeKoVy:IsoHedges}
Eduard Bartl, Radim Belohlavek, Jan Konecny, and Vilem Vychodil.
\newblock Isotone Galois connections and concept lattices with hedges.
\newblock In {\em Proc. 4th International IEEE Conference on Intelligent
  Systems (IEEE IS 2008)}, Varna, Bulgaria, pages 15-24--15-28, 2008.

\bibitem{BaKo:LCAPN}
Eduard Bartl and Jan Konecny.
\newblock {L}-concept analysis with positive and negative attributes.
\newblock {\em Information Sciences}, 360:96--111, 2016.

\bibitem{BaOb}
Konstantin Bazhanov and Sergei~A. Obiedkov.
\newblock Optimizations in computing the Duquenne--Guigues basis of implications.
\newblock {\em Ann. Math. Artif. Intell.}, 70(1-2):5--24, 2014.

\bibitem{BeBe:LinClosure}
Catriel Beeri and Philip~A. Bernstein.
\newblock Computational problems related to the design of normal form
  relational schemas.
\newblock {\em ACM Transactions on Database Systems}, 4(1):30--59, 1979.

\bibitem{Bel:FRS}
Radim Belohlavek.
\newblock {\em Fuzzy Relational Systems: Foundations and Principles}.
\newblock Kluwer Academic/Plenum Publishers, New York, 2002.

\bibitem{BeCoEnMoVy:Prover}
Radim Belohlavek, Pablo Cordero, Manuel Enciso, \'Angel Mora, and
  Vilem Vychodil.
\newblock Automated prover for attribute dependencies in data with grades.
\newblock {\em Int. J. Approximate Reasoning}, 70:51--67, 2016.

\bibitem{BeDBOuVy:TFS}
Radim Belohlavek, Bernard De Baets, Jan Outrata, and Vilem Vychodil.
\newblock Computing the lattice of all fixpoints of a fuzzy closure
  operator.
\newblock {\em IEEE Transactions on Fuzzy Systems}, 18(3):546--557, 2010.

\bibitem{BeKo:Reduction}
Radim Belohlavek and Jan Konecny.
\newblock A reduction theorem to compute fixpoints of fuzzy closure operators.
\newblock {\em Fuzzy Sets and Systems}, 369:132--144, 2019.

\bibitem{BeVy:FUZZ05}
Radim Belohlavek and Vilem Vychodil.
\newblock Implications from data with fuzzy attributes vs.\ scaled binary
  attributes.
\newblock In {\em FUZZ-IEEE 2005}, pages 1050--1055, 2005.

\bibitem{BeVy:ICFCA06}
Radim Belohlavek and Vilem Vychodil.
\newblock Attribute implications in a fuzzy setting.
\newblock In {\em ICFCA 2006}, LNAI 3874, pages 45--60, 2006.

\bibitem{BeVy:GLinClosure}
Radim Belohlavek and Vilem Vychodil.
\newblock Basic algorithm for attribute implications and functional
  dependencies in graded setting.
\newblock {\em Int. J. Found. Comput. Sci.}, 19(2):297--317, 2008.

\bibitem{BeVy:Hedges}
Radim Belohlavek and Vilem Vychodil.
\newblock Formal concept analysis and linguistic hedges.
\newblock {\em Int. J. General Systems}, 41(5):503--532, 2012.

\bibitem{BeVy:ADG1}
Radim Belohlavek and Vilem Vychodil.
\newblock Attribute dependencies for data with grades {I}.
\newblock {\em Int. J. General Systems}, 45(7--8):864--888, 2016.

\bibitem{BeVy:ADG2}
Radim Belohlavek and Vilem Vychodil.
\newblock Attribute dependencies for data with grades {II}.
\newblock {\em Int. J. General Systems}, 46(1):66--92, 2017.

\bibitem{CoMeOc:MultiAdjoint}
Mar\'{\i}a Eugenia Cornejo, Jes\'us Medina, and Francisco Jos\'e Oca\~na.
\newblock Theories, models and bases of attribute implications in
  multi-adjoint concept lattices with hedges.
\newblock {\em Computational and Applied Mathematics}, 45(1):30, 2026.
\newblock doi:10.1007/s40314-025-03391-9.

\bibitem{CoEnLoMo:fcaR}
Pablo Cordero, Manuel Enciso, Domingo L\'opez-Rodr\'{\i}guez, and
  \'Angel Mora.
\newblock {fcaR}, formal concept analysis with {R}.
\newblock {\em The R Journal}, 14(1):341--361, 2022.

\bibitem{DiSe:Complexity}
Felix Distel and Bar\i{}\c{s} Sertkaya.
\newblock On the complexity of enumerating pseudo-intents.
\newblock {\em Discrete Applied Mathematics}, 159(6):450--466, 2011.

\bibitem{Gan:Background}
Bernhard Ganter.
\newblock Attribute exploration with background knowledge.
\newblock {\em Theoretical Computer Science}, 217(2):215--233, 1999.

\bibitem{Gan:NextClosure}
Bernhard Ganter.
\newblock Two basic algorithms in concept analysis.
\newblock In {\em ICFCA 2010}, LNCS 5986, pages 312--340, 2010.
\newblock (Reprint of a 1984 preprint, TH Darmstadt.)

\bibitem{GePo:NDFC}
George Georgescu and Andrei Popescu.
\newblock Non-dual fuzzy connections.
\newblock {\em Archive for Mathematical Logic}, 43(8):1009--1039, 2004.

\bibitem{Gog:LIC}
Joseph~A. Goguen.
\newblock The logic of inexact concepts.
\newblock {\em Synthese}, 19(3--4):325--373, 1969.

\bibitem{GuDu}
Jean-Louis Guigues and Vincent Duquenne.
\newblock Familles minimales d'implications informatives r\'esultant d'un
  tableau de donn\'ees binaires.
\newblock {\em Math. Sci. Humaines}, 95:5--18, 1986.

\bibitem{Haj:VeryTrue}
Petr H\'ajek.
\newblock On very true.
\newblock {\em Fuzzy Sets and Systems}, 124(3):329--333, 2001.

\bibitem{JaKoKr:LinCbO}
Radek Janostik, Jan Konecny, and Petr Krajča.
\newblock Lin{C}b{O}: fast algorithm for computation of the
  Duquenne--Guigues basis.
\newblock {\em Information Sciences}, 572:223--240, 2021.

\bibitem{JaKoKr:Pruning}
Radek Janostik, Jan Konecny, and Petr Krajča.
\newblock Pruning techniques in Lin{C}b{O} for the computation of the
  Duquenne--Guigues basis.
\newblock {\em Information Sciences}, 616:182--203, 2022.

\bibitem{uci}
Markelle Kelly, Rachel Longjohn, and Kolby Nottingham.
\newblock The {UCI} machine learning repository.
\newblock \url{https://archive.ics.uci.edu}.

\bibitem{Ko:Isotone}
Jan Konecny.
\newblock Isotone fuzzy {G}alois connections with hedges.
\newblock {\em Information Sciences}, 181(10):1804--1817, 2011.

\bibitem{Ko:AIPN}
Jan Konecny.
\newblock Attribute implications in {L}-concept analysis with positive
  and negative attributes: validity and properties of models.
\newblock {\em Int. J. Approximate Reasoning}, 120:203--215, 2020.

\bibitem{KrBo:NextClosures}
Francesco Kriegel and Daniel Borchmann.
\newblock {NextClosures}: parallel computation of the canonical base with
  background knowledge.
\newblock {\em Int. J. General Systems}, 46(5):490--510, 2017.

\bibitem{Kuz:CbO}
Sergei~O. Kuznetsov.
\newblock A fast algorithm for computing all intersections of objects
  from an arbitrary semilattice.
\newblock {\em Nauchno-Tekhnicheskaya Informatsiya Seriya 2}, (1):17--20,
  1993.

\bibitem{LoOj:Rearrangement}
Domingo L\'opez-Rodr\'{\i}guez and Manuel Ojeda-Hern\'andez.
\newblock Rearrangement of fuzzy formal contexts for reducing cost of
  algorithms.
\newblock In {\em Conceptual Knowledge Structures (CONCEPTS 2024)}, volume
  14914 of {\em Lecture Notes in Computer Science}, pages 113--122. Springer,
  2024.

\bibitem{LoOjMoBe:FCbO}
Domingo L\'opez-Rodr\'{\i}guez, Manuel Ojeda-Hern\'andez, \'Angel Mora,
  and Carlos Bejines.
\newblock Close-by-One-like algorithms in the fuzzy setting: Theory and
  experimentation.
\newblock {\em Fuzzy Sets and Systems}, 520:109574, 2025.

\bibitem{Mai:TRD}
David Maier.
\newblock {\em The Theory of Relational Databases}.
\newblock Computer Science Press, 1983.

\bibitem{OjLo:DirectOpt}
Manuel Ojeda-Hern\'andez and Domingo L\'opez-Rodr\'{\i}guez.
\newblock Direct-optimal systems of attribute implications in fuzzy
  formal concept analysis.
\newblock {\em Computational and Applied Mathematics}, 45(10):433, 2026.
\newblock doi:10.1007/s40314-026-03823-0.

\bibitem{Pop:GAFC}
Andrei Popescu.
\newblock A general approach to fuzzy concepts.
\newblock {\em Mathematical Logic Quarterly}, 50(3):265--280, 2004.

\bibitem{Stu:Background}
Gerd Stumme.
\newblock Attribute exploration with background implications and exceptions.
\newblock In H.-H. Bock and W.~Polasek, editors, {\em Data Analysis and
  Information Systems}, pages 457--469. Springer, 1996.

\bibitem{Uno:LCM}
Takeaki Uno, Masashi Kiyomi, and Hiroki Arimura.
\newblock {LCM} ver.\,2: Efficient mining algorithms for
  frequent/closed/maximal itemsets.
\newblock In {\em Proc. IEEE ICDM Workshop on Frequent Itemset Mining
  Implementations (FIMI 2004)}, CEUR Workshop Proceedings, vol.~126, 2004.

\bibitem{Vy:WNR1}
Vilem Vychodil.
\newblock On sets of graded attribute implications with witnessed
  non-redundancy.
\newblock {\em Information Sciences}, 329:434--446, 2016.

\bibitem{Vy:WNR}
Vilem Vychodil.
\newblock Computing sets of graded attribute implications with
  witnessed non-redundancy.
\newblock {\em Information Sciences}, 351:90--100, 2016.

\end{thebibliography}
\end{document}